\documentclass[12pt, amsfonts, epsfig, reqno, a4paper]{amsart}
\usepackage[margin=1in]{geometry}
\usepackage{amssymb}
\usepackage{graphicx}
\usepackage[hidelinks]{hyperref}

\usepackage{xcolor}
\usepackage{tikz}
\usetikzlibrary{arrows.meta,positioning,calc,fit}
\usepackage{ytableau}

\numberwithin{equation}{section}

\newtheorem{theorem}{Theorem}[section]
\newtheorem{proposition}[theorem]{Proposition}
\newtheorem{lemma}[theorem]{Lemma}
\newtheorem{corollary}[theorem]{Corollary}

\theoremstyle{definition}
\newtheorem{definition}[theorem]{Definition}

\theoremstyle{remark}
\newtheorem{remark}[theorem]{Remark}

\newcommand{\fs}{\mathfrak{s}}
\newcommand{\bfs}{\boldsymbol{\mathfrak{s}}}
\newcommand{\Z}{\mathbb{Z}}
\newcommand{\fS}{\mathfrak{S}}
\newcommand{\cN}{\mathcal{N}}
\newcommand{\bm}{\boldsymbol{m}}
\newcommand{\cF}{\mathcal{F}}
\newcommand{\cP}{\mathcal{P}}
\newcommand{\cW}{\mathcal{W}}
\newcommand{\half}{\frac{1}{2}}
\newcommand{\Ihalf}{\mathbb{II}}
\newcommand{\qpoch}[2]{(#1;#2)_\infty}
\DeclareMathOperator{\CT}{CT}
\DeclareMathOperator{\Tr}{Tr}
\newcommand{\bk}{\boldsymbol{k}}
\newcommand{\bl}{\boldsymbol{l}}
\newcommand{\bs}{\boldsymbol{s}}
\newcommand{\br}{\boldsymbol{r}}
\newcommand{\sgn}{\mathrm{sgn}}

\tikzset{
	bead/.style={circle,draw=black,fill=black,text=white,
		minimum size=7.2mm,inner sep=0pt,font=\scriptsize},
	hole/.style={circle,draw=black!55,fill=white,text=black!70,
		minimum size=7.2mm,inner sep=0pt,font=\scriptsize},
	hotbead/.style={circle,draw=warmred,very thick,fill=warmred,text=white,
		minimum size=7.8mm,inner sep=0pt,font=\scriptsize\bfseries},
	hothole/.style={circle,draw=warmred,very thick,fill=white,text=warmred,
		minimum size=7.8mm,inner sep=0pt,font=\scriptsize\bfseries},
	neutralpos/.style={circle,draw=black!35,fill=white,text=black!75,
		minimum size=7.2mm,inner sep=0pt,font=\scriptsize},
	flow/.style={draw=inkblue,rounded corners=2pt,fill=blue!4,
		align=center,inner sep=6pt},
	implication/.style={-{Latex[length=2.4mm]},thick,draw=inkblue},
	cell/.style={draw=black!70,minimum size=8mm,inner sep=0pt,font=\small}
}

\newcount\YoungHook

\newcommand{\HookTableau}[1]{%
	\begin{tikzpicture}[
		baseline=(current bounding box.center),
		x=8mm,
		y=8mm,
		every node/.style={font=\small}
		]{\normalsize }
		\foreach \rowlength [count=\i] in {#1} {%
			\foreach \j in {1,...,\rowlength} {%
				
				\global\YoungHook=\numexpr\rowlength-\j+1\relax
				
				\foreach \otherlength [count=\k] in {#1} {%
					\ifnum\k>\i\relax
					\ifnum\otherlength<\j\relax
					\else
					\global\advance\YoungHook by 1\relax
					\fi
					\fi
				}%
				
				\pgfmathtruncatemacro{\xleft}{\j-1}
				\pgfmathtruncatemacro{\ytop}{1-\i}
				\pgfmathsetmacro{\xmid}{\j-0.5}
				\pgfmathsetmacro{\ymid}{0.5-\i}
				
				\draw (\xleft,\ytop) rectangle (\j,-\i);
				\node at (\xmid,\ymid) {\the\YoungHook};
			}%
		}%
	\end{tikzpicture}%
}

\title[Half-indices and N-core]
{A Fermionic Fock Space Method for Half-Indices and N-Core Partitions}

\author{Qian Chao}
\email{chao818@whu.edu.cn}
\address{School of Mathematics and Statistics, Wuhan University, Wuhan 430072, China}

\author{Chenglang Yang}
\email{yangcl@pku.edu.cn}
\address{Institute for Math and AI, Wuhan University, Wuhan 430072, China}

\thanks{Yang was supported in part by the National Natural Science Foundation of China (No. 12401079) and Natural Science Foundation of Hubei (No. 2026AFA008).}


\begin{document}
	
	\begin{abstract}
		We develop a fermionic Fock space method to study the $SU(N)$ half-indices and $N$-core partitions. 
		In particular, we prove that the unflavored $SU(N)_{-2N}$ half-index is the generating function of $N$-core partitions, and establish a connection between the $n$-point functions of the charged Wilson line operators at level $-2N$ and the $n$-point function of $N$-core partitions.  
		We also prove a formula for the flavored $SU(N)_{-2N-1}$ half-indices, and give a description of $n$-point functions of the charged Wilson line operators at level $-2N-1$ in terms of theta functions.  
		As a corollary, our method proves the conjectures of Okazaki and Smith on unflavored $SU(N)_{-2N}$ and $SU(N)_{-2N-1}$ half-indices. 
	\end{abstract}
	
	\maketitle

	\section{Introduction}
	The half-index of a three-dimensional $\mathcal{N}=2$ supersymmetric field theory is a protected partition function on $S^1 \times D^2$ with a boundary condition that preserves two-dimensional $\mathcal{N}=(0,2)$	supersymmetry. 
	For the Neumann gauge boundary conditions,
	supersymmetric localization reduces the path integral to a contour-integral over gauge holonomies
	(see \cite{DimofteGaiottoPaquette17,GaddeGukovPutrov13a,GaddeGukovPutrov13b,OkazakiSmith2024,OkazakiSmith2026,YoshidaSugitama14} for background and examples).
	Recently, Okazaki and Smith initiated a systematic study of Wilson-line
	half-indices for $SU(N)$ Chern-Simons theories with Neumann gauge
	boundary conditions \cite{OkazakiSmith2024}. 
	They found exact and
	conjectural expressions involving Rogers--Ramanujan functions, Jacobi
	theta functions, Appell--Lerch sums, and $q$-difference equations.  In a subsequent work they enlarged the analysis to special unitary,
	symplectic, orthogonal, and exceptional gauge groups and included adjoint
	chiral multiplets \cite{OkazakiSmith2026}.  For adjoint $SU(N)$ theories,
	they observed extensive eta-product structure. Three predictions are especially interesting here:
	\begin{enumerate}
		\item the unflavored $SU(N)_{-2N}$ half-index is identified with the generating function of $N$-core partitions;
		\item the $SU(N)_{-2N}$ half-index with single Wilson line operator insertion has a closed eta function expression;
		\item the unflavored $SU(N)_{-2N-1}$ half-index has a closed eta function expression.
	\end{enumerate}
	
	On the combinatorial side, an integer partition $\lambda = (\lambda_1, \dots, \lambda_l)$ is a sequence of non-increasing positive integers, i.e. $\lambda_1 \geq \lambda_2 \geq \cdots 
	\geq \lambda_l >0$. The $N$-core partitions are integer partitions whose hook lengths are not divisible by $N$. 
	The $N$-core partitions are related to modular representations of symmetric groups (see \cite{CKNS,GarvanKimStanton,JamesKerber} and references therein). 
	In particular,  the generating function of $N$-core partitions is given by
	\begin{equation}
		\label{eq:N-core generating}
		Z_N(Q) := \sum_{\lambda\in\cP_{N\text{-core}}} Q^{|\lambda|}
		= \prod_{m=1}^{\infty} \frac{(1-Q^{Nm})^N}{1-Q^{m}},
	\end{equation}
	where $\cP_{N\text{-core}}$ is the set of $N$-core partitions.
    Recently,
    the second-named author has established a connection between the $N$-core partitions and the topological vertex \cite{Yang}.
    The latter is originally developed to compute the open string amplitudes for toric Calabi--Yau 3-folds,
    and can be expressed in terms of vacuum expectation values in the fermionic Fock space \cite{ADKMV,AKMV,WYZ}. 
    Moreover, the second-named author obtained closed theta-function formulas for the following $m$-point function of $N$-core partitions
	\begin{equation}\label{eqn:def F_N}
		G_N(Q;z_1,...,z_m) := \sum_{\lambda\in\cP_{N\text{-core}}} Q^{|\lambda|} \prod_{j=1}^m (1-z_j^{-N}) \sum_{i\geq 1} z_j^{\lambda_i -i + \frac{1}{2}}.
	\end{equation} 
	Note that the above $m$-point function $G_N(Q;z_1,...,z_m)$ is a modified version of normalized $m$-point function $F_N(Q;z_1,...,z_m)$ in \cite{Yang}. These are the $N$-core analogues of the correlation functions studied by Bloch and Okounkov in \cite{BlochOkounkov}, see also \cite{Zagier}. 
	In particular,
	the $m=1$ case can be expressed by (see equation (5.4) in \cite{Yang})
	\begin{align}\label{eqn:FN 1-point}
		G_N(Q;z) 
		= \left( NZ_N(Q) z^{-N+1/2}\right) \prod_{a=1}^{N-1} \frac{\theta(z\xi_N^a;Q)}{\theta(\xi_N^a;Q)}, 
	\end{align}
	where $\theta(z;Q)=\prod_{r\geq0}(1-zQ^r)(1-Q^{r+1}/z)$,
	and $\xi_N$ is the $N$-th root of unity.
	
	In this paper,
	we develop the fermionic Fock space method to study the $SU(N)$ half-indices.
	We are taking the following contour-integral description as the definition of the unflavored $SU(N)_{-2N}$ half-index (see, for example, \cite{OkazakiSmith2026,YoshidaSugitama14})
	\begin{equation}
		\Ihalf^{SU(N)_{-2N}}(q) := \frac{\qpoch{q}{q}^{2(N-1)}}{N!} \oint \prod_{i=1}^{N-1} \frac{ds_i}{2\pi i s_i} \prod_{i\neq j}^N \qpoch{\frac{s_i}{s_j}}{q} \qpoch{q\frac{s_i}{s_j}}{q},
	\end{equation}
	where  $s_N=\prod_{i=1}^{N-1} s_i^{-1}$, $(s;q)_\infty=\prod_{r\geq0}(1-sq^r)$,
	and the residue integral is understood as taking the constant term of $s_i, 1\leq i \leq N-1$. 
	The Wilson line operators correspond to inserting symmetric polynomials in the counter-integral. To be specific, we define the $SU(N)_{-2N}$ half-index with Wilson line operator insertions by the following symmetric polynomial insertion correlators
	\begin{equation}
		\cW_{2N,\boldsymbol{r}}(q) := \frac{\qpoch{q}{q}^{2(N-1)}}{N!} \oint \prod_{i=1}^{N-1} \frac{ds_i}{2\pi i s_i} \prod_{a=1}^m p_{r_a}(\boldsymbol{s}) \prod_{i\neq j}^N \qpoch{\frac{s_i}{s_j}}{q} \qpoch{q\frac{s_i}{s_j}}{q},
	\end{equation}
	where $\boldsymbol{s} = (s_1,\dots, s_N)$, $\boldsymbol{r} = (r_1,\dots,r_m) \in \Z^m$ and $p_n(\boldsymbol{s}) = \sum_{i=1}^N s_i^n$ is the $n$-th power-sum symmetric polynomial.

	\begin{theorem}
		\label{thm:main1}
		The unflavored $SU(N)_{-2N}$ half-index satisfies
		\begin{equation}
			\Ihalf^{SU(N)_{-2N}}_{\cN,D}(q) = \sum_{\lambda\in\cP_{N\text{-core}}}q^{2|\lambda|} = \prod_{m=1}^{\infty} \frac{(1-q^{2Nm})^N}{1-q^{2m}}.
			\label{eq:main-identity-2N}
		\end{equation}
		Moreover, the single Wilson line operator insertion $\cW_{2N,(r)}(q)$ with $r$ an integer has a very clean form. It is 0 if $r$ is not a multiple of $N$. If $r= hN$, we have
		\begin{equation}
			\label{eq:main-identity-2N-Wilson}
			\cW_{2N,(r)}(q) = (-1)^{(N-1)h} q^{h(hN-N-h)/2} G_N(q^2;q^{-h}),
		\end{equation}
		where $G_N(q^2;q^{-h})$ is a special case of the one-point function of $N$-core partitions defined in \eqref{eqn:def F_N} and has the theta-function formula \eqref{eqn:FN 1-point}.
	\end{theorem}
	Theorem \ref{thm:main1} proves predictions (1) and (2) of Okazaki--Smith \cite{OkazakiSmith2026} as we mentioned above. L\"{u} also proved the prediction (1) using affine Macdonald identities and character orthogonality in \cite{Lu2025}.
	Note that the last expression in \eqref{eq:main-identity-2N} is the classical
	\(N\)-core generating function \eqref{eq:N-core generating} after the substitution \(Q=q^2\).
	In fact, for the general $m$ case,
	we have the following description of $SU(N)_{-2N}$ half-index with $m$ charged Wilson line operators in terms of $m$-point function of $N$-core partitions:
	\begin{theorem}
		\label{thm:main2}
		Let $\boldsymbol{r} = (r_1,\dots,r_m)\in \Z^m$ and $R = \sum_{j=1}^m r_j$, 
		then the $SU(N)_{-2N}$ half-index with Wilson line operator insertions $\cW_{2N,\boldsymbol{r}}(q)$ is $0$ if $N$ does not divide $R$. If $N$ divides $R$, we have
		\begin{equation}
			\cW_{2N,\boldsymbol{r}}(q) = \sum_{\ell=(\ell_1,\dots,\ell_m) \in (\Z/N\Z)^m} \hat{D}_{\ell}(q)  
			\cdot G_N(q^2; q^{-r_1/N} \xi_N^{\ell_1},..., q^{-r_m/N} \xi_N^{\ell_m}),
			\label{eq:main-identity-2NWilson}
		\end{equation}
		where $\hat{D}_{\ell}$ is a finite Fourier transform coefficient defined in Theorem \ref{thm:n-point-Wilson}. 
	\end{theorem}
	
	Our method also applies to the \emph{flavored} \(SU(N)_{-2N-1}\) half-indices with or without Wilson line operator insertions. The half-index $\Ihalf^{SU(N)_{-2N-1}}(x,q)$ in this paper is defined to be
	\begin{equation}\label{eqn:def SUN-2N-1xq}
		\Ihalf^{SU(N)_{-2N-1}}(x,q) := \frac{\qpoch{q}{q}^{2(N-1)}}{N!} \oint \prod_{i=1}^{N-1} \frac{ds_i}{2\pi i s_i} \prod_{i\neq j}^N \qpoch{\frac{s_i}{s_j}}{q} \qpoch{q\frac{s_i}{s_j}}{q} \prod_{i=1}^N \theta\left(\frac{s_i}{x};q\right),
	\end{equation}
	where we still set $s_N=\prod_{i=1}^{N-1} s_i^{-1}$.
	When restricting to $x = q^{-\half}$, 
	\eqref{eqn:def SUN-2N-1xq} recovers the unflavored $SU(N)_{-2N-1}$ half-index in \cite{OkazakiSmith2026}. Similarly, the corresponding Wilson line correlators are defined by adding symmetric polynomials inside the residue integral
	\begin{align}
		\begin{split}
		\cW_{2N+1,\boldsymbol{r}}(x,q) := 
		\frac{\qpoch{q}{q}^{2(N-1)}}{N!}
		 \oint \prod_{j=1}^{N-1} \frac{ds_j}{2\pi i s_j} \prod_{a=1}^m p_{r_a}(\boldsymbol{s})
		\prod_{i\neq j}^N \qpoch{\frac{s_i}{s_j}}{q} \qpoch{q\frac{s_i}{s_j}}{q} \prod_{i=1}^N \theta\left(\frac{s_i}{x};q\right).
		\end{split}
	\end{align}
	We prove the following result for \(SU(N)_{-2N-1}\) half-indices:
	\begin{theorem}
		\label{thm:main3}
		The flavored \(SU(N)_{-2N-1}\) half-index satisfies
		\begin{equation}
			\label{eq:main-identity-2N-1}
			\Ihalf^{SU(N)_{-2N-1}}_{\cN,D}(x,q) = \frac{(q^{2N+1};q^{2N+1})_{\infty}^{N-1} (q^N;q^N)_{\infty}}{(q;q)_{\infty}} \theta\left((-1)^{N+1} x^{-N}; q^N\right).
		\end{equation}
		The \(SU(N)_{-2N-1}\) half-index with Wilson line operator insertion satisfies
		\begin{equation}
			\cW_{2N+1;\boldsymbol r}(x;q)
			=\frac{(-1)^{NR}x^R(q^N;q^N)_\infty}{(q;q)_\infty}
			S_{N,\boldsymbol r}(q)
			\theta\!\left((-1)^{N+1}q^{-R}x^{-N};q^N\right),
			\label{eq:main-identity-2N-1Wilson}
		\end{equation}
		where \(S_{N,\boldsymbol r}(q)\) is given by \eqref{eq:def-S(q)}. 
		Taking $x=q^{-1/2}$ in \eqref{eq:main-identity-2N-1} proves the prediction (3) of Okazaki--Smith \cite{OkazakiSmith2026}.
	\end{theorem}
	
	The organization of the rest of this paper is as follows.
	In Section~\ref{sec:preliminaries},
	we fix notations and give a brief introduction on partitions, fermionic Fock space and vertex operators.
	In Section~\ref{sec:2N-case}, we deal with the $SU(N)_{-2N}$ theory and prove Theorem~\ref{thm:main1} and Theorem~\ref{thm:main2}. 
	In Section~\ref{sec:2N_1-case}, we consider the $SU(N)_{-2N-1}$ theory and prove Theorem~\ref{thm:main3}. 
	
	\section{Notation and preliminaries}
	\label{sec:preliminaries}
	
	In this section, we review some basic definitions concerning partitions, Maya sets, fermionic Fock space and vertex operators.
	
	\subsection{Partitions and $N$-cores}
	Here we review some basic concepts about partitions. For more details, readers may refer to the classical references \cite{Mac} and \cite{JamesKerber}.
	\begin{definition}
		A \emph{partition} is a weakly decreasing finite sequence of positive
		integers
		\begin{align*}
			\lambda=(\lambda_1,\lambda_2,\dots,\lambda_l),
			\qquad
			\lambda_1\geq\lambda_2\geq\cdots\geq \lambda_l > 0.
		\end{align*}
		The length of the partition is $l = l(\lambda)$. The size of the partition is $|\lambda| = \lambda_1 +\cdots + \lambda_l$. For $i>l$, we set $\lambda_i=0$ by convention.
	\end{definition}
	
	The Young diagram of a partition $\lambda$ has \(\lambda_i\) boxes in row \(i\), with rows numbered
	from top to bottom and columns numbered from left to right.
	For example, \(\lambda=(5,3,3,1)\) has the following Young diagram:
	\begin{center}
		\ydiagram{5,3,3,1}
	\end{center}
	
	For a box \(s=(i,j)\) in Young diagram of $\lambda$, its \emph{hook} consists of the box itself, all boxes strictly to its right in row \(i\) called the arm, and all boxes strictly below it in column \(j\) called the leg. The number of boxes in this hook is its \emph{hook length} \(h_\lambda(i,j)\).
	Let \(\lambda^t\) denote the transpose partition, so that
	\(\lambda_j^t\) is the height of column \(j\) in Young diagram of $\lambda$. In other words, the Young diagram of $\lambda^t$ is obtained by reflecting the Young diagram of $\lambda$ across the main diagonal. Counting the arm, the leg, and the starting box gives
	\begin{equation}
		h_\lambda(i,j)
		=(\lambda_i-j)+(\lambda_j^t-i)+1.
		\label{eq:hook-length}
	\end{equation}
	For example,  we have following Young tableau for \(\lambda=(5,3,3,1)\) with hook length filled in each box:
	\begin{center}
		\HookTableau{5,3,3,1}
	\end{center}

	\begin{definition}
		A partition is an \emph{\(N\)-core} if none of its hook lengths is divisible by \(N\). 
	\end{definition}
	There is a well-known bijection \cite{GarvanKimStanton} between the set of $N$-core partitions $\cP_{N\text{-core}}$ and
	$$ L_N =  \big\{\boldsymbol k=(k_1,\ldots,k_N)\in\Z^N:
	\sum_{j=1}^Nk_j=0\big\}. $$ 
	The precise map will be given below using the Maya set notation,  see also \cite{BJV}. Moreover, one has
	\begin{equation}
		|\lambda(\boldsymbol k)|
		=d(\boldsymbol k)
		:=\frac N2\sum_{j=1}^Nk_j^2
		- \sum_{j=1}^N jk_j,
		\label{eq:core-size}
	\end{equation}
	and therefore the generating function of $N$-core partitions has the form
	\begin{equation}
		\sum_{\lambda\in\cP_{N\text{-core}}}q^{|\lambda|}
		= \sum_{\boldsymbol{k} \in L_N }q^{d(\boldsymbol{k})}.
	\end{equation}
	
	\subsection{Maya sets for partitions} We review the Maya set convention for partitions. See \cite{BJV,JamesKerber,OkounkovInfiniteWedge} for more details.
	
	Given a partition $\lambda$, its Maya set $S_\lambda$ is defined by
	\[ S_\lambda = \{\lambda_i -i +1/2 : i \geq1\} \subset \Z+1/2. \]
	One may encode $S_\lambda$ as a 0/1-sequence $\bfs(\lambda) = (\fs_i)_{i\in \Z+1/2}$ via
	\begin{align*}
		\fs_i = \left\{\begin{matrix}
			0, & \text{if}\ i\in S_\lambda,\\
			1, &\text{otherwise}. 
		\end{matrix} \right.
	\end{align*} 
	We define a mod $N$ sequence $\bfs^N(\lambda) = (\bfs_1,...,\bfs_N)$ where each subsequence $\bfs_j = (\fs_i)_{i \equiv -j+1/2(\text{mod $N$})}$ contains entries whose indices are of the form $kN-j+1/2$ for $k\in \Z$.
	\begin{definition}
		A 0/1 sequence $\bfs$ is called \emph{flush} if it is of the form
		$(...000111...)$; in other words there exists an integer $k$ such that $\fs_i=0$ for all $i< k$ and $\fs_i=1$ for all $i>k$.
		A mod $N$ sequence $\bfs^N(\lambda) = (\bfs_1,...,\bfs_N)$ is called flush if each $\bfs_j$ is flush. 
	\end{definition}
	For a flush mod $N$ sequence $\bfs^N(\lambda)$ and each $1\leq j\leq N$, we let $k_j$ be the largest integer such that $\fs_{Nk_j-j+1/2}=0$, and denote the corresponding index by 
	\begin{equation}
		\label{eq:def-b(k)}
		b_j = Nk_j-j+1/2.
	\end{equation}
	Thus $b_j$ is the largest element of the Maya set in the residue class corresponding to $\bfs_j$. In fact, we have $\sum k_j =0$ and this is exactly the bijection between $\cP_{N\text{-core}}$ and $L_N$. Computing $|\lambda|$ from the contributions of the individual subsequences gives \eqref{eq:core-size}.

	\begin{lemma}[Equivalent definitions of $N$-core partitions]
		\label{lem:N-core-property}
		The following conditions are equivalent:
		\begin{enumerate}
			\item the partition $\lambda$ is an $N$-core;
			\item the sequence $\bfs^N(\lambda)$ is flush;
			\item its Maya set $S_\lambda$ satisfies $S_\lambda - N \subset S_\lambda$.
		\end{enumerate}
	\end{lemma}
	\begin{proof}
		First, note that $S_\lambda$ is exactly the index set of 0's in $\bfs^N$. Then (2) and (3) are equivalent by definition. Next we prove (1) is equivalent to (2). The complement of Maya set has the form
		\[ (\Z + \half)\setminus S_\lambda = \{ j - \lambda^t_j - \half: j>0\in\Z \}.\]
		
		Let $a_i = \lambda_i - i +\half, b_j =  j - \lambda^t_j - \half$, then $a_i - b_j = h_{\lambda}(i,j)$ as long as $a_i-b_j>0$. The sequence $\boldsymbol{s}^N(\lambda)$ is not flush if and only if there exists a pair $(s_A=1,s_B=0)$ with $B = A + kN$ for some positive integer $k$. This is equivalent to the existence of $i,j\in \Z$ such that $A= b_j, B= a_i$ and $kN = a_i - b_j = h_{\lambda}(i,j)$.
	\end{proof}
	
	\subsection{The Fermionic Fock Space}
	In this subsection, we introduce the fermionic Fock space formulation and some operators acting on this space. A classical reference from Kyoto school is \cite{DJM}; see also \cite{Kac}, \cite{OkounkovInfiniteWedge}.
	
	Let $S=\{a_1>a_2>\cdots\} \subset \mathbb{Z}+\half$ satisfy the condition that both
	\begin{align}
		\label{eqn:def S+S-}
		S_-=(\mathbb{Z}_{\leq 0}-\half)\setminus S
		\qquad\text{and}
		\qquad S_+=S \setminus(\mathbb{Z}_{\leq 0}-\half)
	\end{align}
	are finite. We denote the following semi-infinite wedge product by $v_S$
	\begin{align*}
		v_S
		=\underline{a_1}\wedge\underline{a_2}\wedge\underline{a_3}\wedge\cdots.
	\end{align*}
	
	The fermionic Fock space $\mathcal{F}$ is the linear space over $\mathbb{C}$ with basis $\{v_S\}$. Let $(\cdot,\cdot)$ be the inner product on $\mathcal{F}$ such that $\{v_S\}$ is an orthonormal basis. There is a natural grading on $\mathcal{F}$ called the charge. For any basis vector $v_S$,
	\begin{align*}
		\text{charge}(v_S)= |S_+|-|S_-| .
	\end{align*}
	We denote by $\mathcal{F}^{(0)}$ the charge zero subspace. As $\lambda$ runs over all partitions, the vectors
	\begin{align}
		|\lambda\rangle
		=\underline{\lambda_1-\half}\wedge\underline{\lambda_2-\frac{3}{2}}\wedge\cdots
	\end{align}
	form a basis of $\mathcal{F}^{(0)}$. We call the empty partition vector $|\emptyset\rangle = \underline{-\half}\wedge\underline{-\frac{3}{2}}\wedge\cdots$ the vacuum vector, which is also denoted by $|0\rangle$.

	The fermions $\{\psi_k\}_{k\in\mathbb{Z}+\half}$ and $\{\psi^*_k\}_{k\in\mathbb{Z}+\half}$ are two families of operators acting on the fermionic Fock space $\mathcal{F}$.
	The action of $\psi_k$ on a vector $v$ is given by
	\begin{align*}
		\psi_k \cdot v = \underline{k}\wedge v,
	\end{align*}
	and $\psi_k^*$ is the adjoint operator of $\psi_k$ with respect to $(\cdot,\cdot)$. The fermionic fields are defined by the following generating functions:
	\begin{align*}
		\psi(z)=
		\sum_{k\in\mathbb{Z}+\half} \psi_k z^{k},
		\qquad\psi^*(w)=
		\sum_{k\in\mathbb{Z}+\half} \psi^*_k w^{-k}.
	\end{align*}
	
	We use $\mathcal{F}^*$ to represent the dual space of $\mathcal{F}$.
	For a vector $|v\rangle\in\mathcal{F}$,
	we write $\langle v| \in \mathcal{F}^*$ for its dual vector.
	The vacuum expectation value of an operator $A$ is defined by
	\begin{align*}
		\langle v_1| A |v_2\rangle
		:=(|v_1\rangle, A |v_2\rangle)
		=(A^* |v_1\rangle, |v_2\rangle),
	\end{align*}
	where $A$ is a linear operator acting on the fermionic Fock space and $A^*$ is its adjoint. For $|v_1\rangle = |v_2\rangle = |0\rangle$, we abbreviate it as $\langle A \rangle = \langle0|A|0\rangle$.

	We introduce some operators acting on the fermionic Fock space $\mathcal{F}$. Let us start with the bosons which are  defined by
	\begin{align}\label{eqn:def alphan}
		\alpha_n = \sum_{k\in\mathbb{Z}+\half} \psi_{k} \psi^*_{k+n},
		\ n\in\mathbb{Z}\setminus\{0\}.
	\end{align}
	They satisfy the following commutation relation
	\begin{align*}
		[\alpha_m, \alpha_n]=m\delta_{m,-n} \cdot \text{Id}.
	\end{align*}
	Notice that the adjoint of $\alpha_n$ is $\alpha_{-n}$. 
	The vertex operators are defined by
	\begin{align*}
		\Gamma_\pm(z)
		=\exp\Big(\sum_{n=1}^\infty \frac{z^n}{n} \alpha_{\pm n}\Big).
	\end{align*}
	The vertex operators satisfy the following commutation relations
	\begin{align}\label{eqn:comm Gammapm1}
		\Gamma_\pm(z)^{\epsilon}\Gamma_{\pm}(w)^{\delta}&=\Gamma_{\pm}(w)^{\delta}\Gamma_\pm(z)^{\epsilon}, \\
		\label{eqn:comm Gammapm2}
		\Gamma_+(z)^{\epsilon}\Gamma_-(w)^{\delta}&=(1-zw)^{-\epsilon\delta} \Gamma_-(w)^{\delta}\Gamma_+(z)^{\epsilon}, 
	\end{align}
	with $\epsilon,\delta\in \{1,-1\}$ and $|zw|<1$.

	The charge operator is defined by $C := \sum_{k\in\mathbb{Z}+\half} (\psi_{k} \psi^*_{k} -1_{k<0} )$ and satisfies
	\begin{align*}
		C\ v_S
		=(|S_+|-|S_-|)  v_S
		=\text{charge}(v_S) \cdot v_S.
	\end{align*}
	The energy operator is defined by
	$L_0= \sum_{k\in\mathbb{Z}+\half} k (\psi_{k} \psi^*_{k}-1_{k<0} )$. On $\cF^{(0)}$ it satisfies
	\begin{align}\label{eqn:action L0}
		L_0\ |\lambda\rangle
		=|\lambda| \cdot |\lambda\rangle.
	\end{align}
	It satisfies the following conjugation relation with $\Gamma_{\pm}$:
	\begin{equation}
		\label{eq:comm-energy-Gamma}
		Q^{L_0} \Gamma_+(z)^{\pm} Q^{-L_0} = \Gamma_+(Q^{-1}z)^{\pm}, \
		Q^{L_0} \Gamma_-(z)^{\pm} Q^{-L_0} = \Gamma_-(Qz)^{\pm}.
	\end{equation}
	
	The translation operator $R$ is defined by
	\begin{align}\label{eqn:def R}
		R\ \underline{a_1}\wedge\underline{a_2}\wedge\underline{a_3}\wedge\dots
		=\underline{a_1+1}\wedge\underline{a_2+1}\wedge\underline{a_3+1}\wedge\cdots.
	\end{align}
	From the definitions of $\psi_k$ and $\psi^*_k$,
	we have $R \psi_k R^{-1}=\psi_{k+1}$ and $R \psi^*_k R^{-1}=\psi^*_{k+1}$.
	Correspondingly,
	at the level of fermionic fields,
	we have
	\begin{align}
		R^N \psi(z) R^{-N}=z^{-N}\psi(z)
		\qquad\text{and}\qquad
		R^N \psi^*(z) R^{-N}=z^N \psi^*(z)
	\end{align}
	for any integer $N$. Equation \eqref{eqn:def alphan} tells us how to construct the bosons from fermions.
	In the opposite direction,
	one can reconstruct the fermionic fields using the following formulas:
	\begin{align}\label{eq: psi-as-gamma}
		\psi(z)
		&=z^{C-\half}
		R \Gamma_-(z) \Gamma_+(z^{-1})^{-1},
		\\
		\psi^*(z)
		&=R^{-1}z^{-C+\half}
		\Gamma_-(z)^{-1} \Gamma_+(z^{-1}).
	\end{align}
	
	A direct computation shows that above operators satisfy the following conjugate relations for any integer $N$:
	\begin{align}
		\label{eqn:comm CRGamma}
		Q^C \Gamma_\pm(z) Q^{-C}
		&=\Gamma_\pm(z),\\ 
		R^{N} \Gamma_\pm(z) R^{-N}
		&=\Gamma_\pm(z), \\
		\label{eqn:comm RCH}
		R^{N} C R^{-N}&=C-N,
		\\
		R^{N} L_0 R^{-N}&=L_0 -N C +N^2/2. 
	\end{align}

	\section{The $SU(N)_{-2N}$-Half Index}\label{sec:2N-case}
	In this section, we study the $SU(N)_{-2N}$ half-index and its Wilson line insertions. The main strategy is to compute a trace on the fermionic Fock space in two different ways. One computation recovers the product of theta functions in the definition of the $SU(N)_{-2N}$ half-index, while the other yields the generating function $N$-core partitions through an orthogonality relation.
	
	\subsection{The pure half-index as a fermionic trace}
	We treat $q$ as a formal variable. For analytic specializations we assume $0<|q|<1$. Recall the $q$-Pochhammer symbol is defined by
	\begin{equation}
		(z;q)_\infty:=\prod_{r\geq0}(1-zq^r), 
	\end{equation}
	and the unflavored $SU(N)_{-2N}$ half-index is defined by
	\begin{equation}
		\label{eq:def 2N half-index}
		\Ihalf^{SU(N)_{-2N}}(q):= \frac{1}{N!}(q;q)_\infty^{2(N-1)} \CT_{s_1\cdots s_N=1} \prod_{i\ne j} \left(\frac{s_i}{s_j};q\right)_\infty \left(q\frac{s_i}{s_j};q\right)_\infty,
	\end{equation}
	where $\CT_{s_1\cdots s_N=1}$ means taking the constant term of $s_i$ with the condition $s_1\cdots s_N=1$.
	
	Define
	\begin{equation}
		\Delta_N(\boldsymbol s;q)
		:=(q;q)_\infty^{N-1} \prod_{1\leq i<j\leq N} s_j
		\theta(s_i/s_j;q),
		\label{eq:Delta-definition}
	\end{equation}
	where $\boldsymbol s = (s_i)_{i=1}^N$  and $\theta(z;q) = \left(z;q\right)_{\infty} \left( qz^{-1};q \right)_{\infty}$.
	Then the half-index $\Ihalf^{SU(N)_{-2N}}(q)$ can be rewritten as
	\begin{equation}
		\Ihalf^{SU(N)_{-2N}}(q)
		=\frac1{N!}\CT_{s_1\cdots s_N=1}
		\Delta_N(\boldsymbol s;q)
		\Delta_N(\boldsymbol s^{-1};q),
		\label{eq:half-index-Delta}
	\end{equation}
	where we use the notation $\boldsymbol s^{-1}$ for $(s_i^{-1})_{i=1}^N$.
	
	Consider the following trace on $\cF^{(0)}$
	\begin{equation}
		\label{eq: def-T}
		\begin{aligned}
			T(\boldsymbol s;q) &:= \Tr_{\cF^{(0)}}\left(
			q^{L_0}\psi(s_1^{-1})\cdots\psi(s_N^{-1})R^{-N}
			\right) \\
			&= \sum_{\lambda }
			\left\langle\lambda\left| q^{L_0}
			\psi(s_1^{-1})\cdots\psi(s_N^{-1})R^{-N}
			\right|\lambda\right\rangle.
		\end{aligned}
	\end{equation}
	
	\begin{proposition}
		\label{prop: trace-eq-Delta}
		The unflavored $SU(N)_{-2N}$ half-index can be expressed in terms of the trace function $T(\boldsymbol s;q)$ as follows:
		\begin{equation}
			\Ihalf^{SU(N)_{-2N}}(q)
			=\frac1{N!}\CT_{s_1\cdots s_N=1}
			T(\boldsymbol s;q)
			T(\boldsymbol s^{-1};q).
			\label{eq:half-index-trace}
		\end{equation}
	\end{proposition}
	\begin{proof}
		We will show that $T(\boldsymbol s;q) 
			= \prod_{i=1}^N  s_i^{1/2}   \cdot \Delta_N(\boldsymbol s;q)$.
		Then the expression \eqref{eq:half-index-trace} follows directly from \eqref{eq:half-index-Delta}.
		
		First we use the reconstruction formula \eqref{eq: psi-as-gamma} to
		rewrite the trace $T(\boldsymbol s;q)$ as
			\begin{align*}
				T(\boldsymbol s;q) &= \Tr_{\cF^{(0)}} \Big( q^{L_0} \prod_{i=1}^N \big( s_i^{-C+1/2} R \Gamma_-(s_i^{-1}) \Gamma_+(s_i)^{-1} \big)  \cdot R^{-N}  \Big).
			\end{align*}
		We next move every term containing $R$ and $C$ to the rightmost and simplify the expression, using the commutation relations \eqref{eqn:comm CRGamma}-\eqref{eqn:comm RCH} and the fact that both $C$ and $R$ commute with $\Gamma_{\pm}$. The powers of $R$ cancel and $C | \lambda\rangle =0$ since $|\lambda\rangle$ has charge 0. This gives
		\begin{align}\label{eqn:T as tr}
			\begin{split}
			T(\boldsymbol s;q) &=  \Tr_{\cF^{(0)}} \Big( q^{L_0} \prod_{i=1}^N ( s_i^{i-1/2}  \Gamma_-(s_i^{-1}) \Gamma_+(s_i)^{-1} )   \Big)  \\
			&=  (\prod_{i=1}^N  s_i^{i-1/2} ) 
			\cdot \Tr_{\cF^{(0)}} \Big(  q^{L_0} \prod_{i=1}^N \left( \Gamma_-(s_i^{-1}) \Gamma_+(s_i)^{-1} \right)   \Big).
			\end{split}
		\end{align}	
		
		Next we need to compute $\Tr_{\cF^{(0)}} \big(  q^{L_0} \prod_{i=1}^N \left( \Gamma_-(s_i^{-1}) \Gamma_+(s_i)^{-1} \right)  \big)$. Here we use the cyclicity of the trace. Using the commutation relations \eqref{eqn:comm Gammapm1}, \eqref{eqn:comm Gammapm2} and \eqref{eq:comm-energy-Gamma}, we can move all $\Gamma_-$ terms to the left and keep $\Gamma_+$ terms on the right:
		\begin{align*}
			\Tr_{\cF^{(0)}} \Big( q^{L_0} \prod_{i=1}^N ( \Gamma_-(s_i^{-1}) \Gamma_+(s_i)^{-1} ) \Big) 
			=  \prod_{i<j} (1- \frac{s_i}{s_j} )  
			\cdot \Tr_{\cF^{(0)}}  \Big( \prod_{i=1}^N \Gamma_-(q s_i^{-1})   q^{L_0} \prod_{i=1}^N  \Gamma_+(s_i)^{-1} \Big).
		\end{align*}
		Consider the following operation: first move the product of $\Gamma_+(s_i)^{-1}$ to the leftmost by cyclicity; next move it back to the rightmost using the commutation relations. Repeating this procedure $M$ times gives
		\begin{align*}
			&\qquad\Tr_{\cF^{(0)}}  \big( \prod_{i=1}^N \Gamma_-(q s_i^{-1})   q^{L_0} \prod_{i=1}^N  \Gamma_+(s_i)^{-1} \big)\\ 
			&=  \prod_{r=1}^M \prod_{i,j=1}^N (1- q^r \frac{s_i}{s_j} ) \cdot\Tr_{\cF^{(0)}}  \Big( \prod_{i=1}^N \Gamma_-(q s_i^{-1})   q^{L_0} \prod_{i=1}^N  \Gamma_+(q^M s_i)^{-1} \Big).
		\end{align*}
		Letting $M\rightarrow \infty$ and use $0 < |q| < 1$, we have
		\begin{align*}
			\Tr_{\cF^{(0)}}  \Big( \prod_{i=1}^N \Gamma_-(q s_i^{-1})   q^{L_0} \prod_{i=1}^N  \Gamma_+(s_i)^{-1} \Big)
			&= \prod_{r=1}^\infty \prod_{i,j=1}^N \big(1- q^r \frac{s_i}{s_j}\big) \cdot \Tr_{\cF^{(0)}}  \Big( \prod_{i=1}^N \Gamma_-(q s_i^{-1})   q^{L_0} \Big).
		\end{align*}
		
		We apply the same operation to the remaining part inside the trace: first move $q^{L_0}$ to the far left by cyclicity, and then commute it all the way to the far right. Repeating it produces no additional factors, just canceling the $\Gamma_-$ terms. This gives
		\begin{align*}
			\Tr_{\cF^{(0)}}  \Big( \prod_{i=1}^N \Gamma_-(q s_i^{-1})   q^{L_0} \prod_{i=1}^N  \Gamma_+(s_i)^{-1} \Big)
			&=  \prod_{r=1}^\infty\prod_{i,j=1}^N (1- q^r \frac{s_i}{s_j})\cdot \Tr_{\cF^{(0)}}  (  q^{L_0} )\\
			&= \prod_{r=1}^\infty \prod_{i,j=1}^N (1- q^r \frac{s_i}{s_j}) \cdot \prod_{r=1}^\infty (1-q^r)^{-1}.
		\end{align*} 
		Each diagonal pair $i=j$ produces a factor $(q;q)_\infty$, which contributes $(q;q)_\infty^N$ in total. The trace of $q^{L_0}$ cancels one of them, leaving $(q;q)_\infty^{N-1}$.
		
		Combine these identities, we obtain
		\begin{equation}
			\Tr_{\cF^{(0)}} \Big(  q^{L_0} \prod_{i=1}^N \left( \Gamma_-(s_i^{-1}) \Gamma_+(s_i)^{-1} \right)   \Big) = (q;q)_\infty^{N-1}\cdot
			\prod_{1\leq i<j\leq N}\theta(s_i/s_j;q).
		\end{equation}
		Therefore, by \eqref{eqn:T as tr} we have
			\begin{align*}
				T(\boldsymbol s;q) = \prod_{i=1}^N  s_i^{i-1/2} \cdot (q;q)_\infty^{N-1}\cdot
				\prod_{1\leq i<j\leq N}\theta(s_i/s_j;q) = \prod_{i=1}^N  s_i^{1/2}  \cdot \Delta_N(\boldsymbol s;q).
			\end{align*}
		This proves \eqref{eq:half-index-trace}.
	\end{proof}
	
	\subsection{Fermionic trace as a generating function of $N$-core partitions}
	In this subsection we evaluate the trace function $T(\boldsymbol s;q)$ using the Maya set of $\lambda$, which expresses $T(\boldsymbol s;q)$ as an expansion in $q$ and $\bs$. An orthogonality lemma shows that the constant term of the product of $T(\boldsymbol s;q)$ and $T(\boldsymbol s^{-1};q)$ produces the generating function of $N$-core partitions, proving the first part of Theorem~\ref{thm:main1}. 
	
	Expanding the trace $T(\bs;q)$ over all partitions $\lambda$ gives the second line of \eqref{eq: def-T}, and using \eqref{eqn:action L0}, we have
	\begin{equation}
		\begin{aligned}
			T(\boldsymbol s;q) = \sum_{\lambda } q^{|\lambda|}
			\left\langle\lambda\left| 
			\psi(s_1^{-1})\cdots\psi(s_N^{-1})R^{-N}
			\right|\lambda\right\rangle.
		\end{aligned}
	\end{equation}
	
	Recall that an $N$-core partition $\lambda$ corresponds to a flush mod $N$ sequence $\bfs^N(\lambda) = (\bfs_1,\dots,\bfs_N)$, and $b_j$ is the highest index in $\bfs_j$ such that $\fs_{b_j} =0$. An important observation is the following lemma:
	\begin{lemma}
		\label{lemma:key}
		The vacuum expectation value $\left\langle\lambda\left| \psi(s_1^{-1})\cdots\psi(s_N^{-1})R^{-N} \right|\lambda\right\rangle $
		vanishes unless $\lambda$ is an $N$-core partition. Moreover, when $\lambda$ is an $N$-core partition we have
		\begin{equation}
			\left\langle\lambda\left| 
			\psi(s_1^{-1})\cdots\psi(s_N^{-1})R^{-N}
			\right|\lambda\right\rangle = \sum_{\sigma\in \fS_N} \operatorname{sgn}(\sigma) \prod_{i=1}^N s_i^{-b_{\sigma(i)}(\lambda)}.
		\end{equation}
	\end{lemma}
	\begin{proof}
		Let $S_{\lambda}$ be the Maya set of $\lambda$. The translation operator $R$ acts on $|\lambda\rangle$ by adding 1 to each $\lambda_i$. Therefore the Maya set of $R^{-N}|\lambda\rangle$ is $S_{\lambda}-N := \{k-N: k\in S_{\lambda}\}$. A product of $N$ fermions can turn $S_{\lambda}-N$ into $S_{\lambda}$ if and only if $ S_{\lambda}-N \subset S_{\lambda} $, which is equivalent to $\lambda$ being an $N$-core partition by Lemma \ref{lem:N-core-property}. Assume $\lambda$ is an $N$-core partition, then $S_{\lambda}\setminus\left(S_{\lambda}-N\right) = \left\{b_1(\lambda),\dots, b_{N}(\lambda)\right\}$ since $b_j$ is defined to be the largest element in each residue class of $S_\lambda$.
		Any non-zero term in the vacuum expectation value must have form
		\[\left\langle\lambda\left| 
		\psi_{b_{\sigma(1)}}s_1^{-b_{\sigma(1)}}\cdots\psi_{b_{\sigma(N)}}s_N^{-b_{\sigma(N)}}R^{-N}
		\right|\lambda\right\rangle = (-1)^\delta \prod_{i=1}^N s_i^{-b_{\sigma(i)}(\lambda)}. \]
		The sign $(-1)^\delta$ comes from rearranging the Maya set into decreasing order. We want to show the sign is exactly $\operatorname{sgn}(\sigma)$. Here $\sgn(\sigma)$ is the sign of rearranging $b_{\sigma(1)},\dots,b_{\sigma(N)}$ into $b_1,\dots,b_N$. For the list $(b_1,\dots,b_N, S_\lambda - N)$, using definition \eqref{eq:def-b(k)}, the number of inversions needed for a decreasing order can be computed by
		\begin{align*}
			\sum_{i<j} |k_i-k_j| \equiv (N+1) \sum_j k_j -2\sum_j jk_j \equiv 0 \pmod{2}.
		\end{align*}
		Therefore we have
		\[\left\langle\lambda\left| 
		\psi(s_1^{-1})\cdots\psi(s_N^{-1})R^{-N}
		\right|\lambda\right\rangle = \sum_{\sigma\in \fS_N} \operatorname{sgn}(\sigma) \prod_{i=1}^N s_i^{-b_{\sigma(i)}(\lambda)}.\]
	\end{proof}
	
	Using Lemma~\ref{lemma:key}, the bijection between $N$-core partitions and $ L_N $, and identity \eqref{eq:core-size}, we can rewrite the trace in the following form
	\begin{equation}
		\begin{aligned}
			\label{eq:T(s)-expansion}
			T(\boldsymbol s;q) = \sum_{\boldsymbol{k}\in L_N } q^{d(\boldsymbol k)} \sum_{\sigma\in \fS_N} \operatorname{sgn}(\sigma) \prod_{i=1}^N s_i^{-b_{\sigma(i)}(\boldsymbol{k})},
		\end{aligned}
	\end{equation}
	or equivalently 
	\begin{equation}
		\begin{aligned}
			\label{eq:Delta-expansion}
			\Delta_{N}(\boldsymbol s;q) = \sum_{\boldsymbol{k}\in L_N } q^{d(\boldsymbol k)} \sum_{\sigma\in \fS_N} \operatorname{sgn}(\sigma) \prod_{i=1}^N s_i^{-b_{\sigma(i)}(\boldsymbol{k})-\half}.
		\end{aligned}
	\end{equation}
	
	Recall that the half-index is obtained by taking constant term of the product of two trace functions: 
	\begin{align*}
		&\Ihalf^{SU(N)_{-2N}}(q)
		=\frac1{N!}\CT_{s_1\cdots s_N=1}T(\boldsymbol s;q)T(\boldsymbol s^{-1};q) \\
		&\qquad= \frac1{N!} \sum_{\boldsymbol{k}, \boldsymbol{l}\in L_N } q^{d(\boldsymbol k)+d(\boldsymbol{l})} 
		\sum_{\sigma, \tau\in \fS_N}\CT_{s_1\cdots s_N=1} \Big(\operatorname{sgn}(\sigma) \prod_{i=1}^N s_i^{b_{\sigma(i)}(\boldsymbol{k})}\Big) \Big(\operatorname{sgn}(\tau) \prod_{i=1}^N s_i^{-b_{\tau(i)}(\boldsymbol{l})} \Big) .
	\end{align*}
	The following orthogonality relation simplifies the constant term of this product:
	\begin{lemma}
		\label{lemma:ct-orth}
		The constant term of the product satisfies
		\begin{equation}
			\CT_{s_1\cdots s_N=1} \Big(\operatorname{sgn}(\sigma) \prod_{i=1}^N s_i^{b_{\sigma(i)}(\boldsymbol{k})}\Big) \Big(\operatorname{sgn}(\tau) \prod_{i=1}^N s_i^{-b_{\tau(i)}(\boldsymbol{l})}\Big) = \delta_{\sigma,\tau} \delta_{\boldsymbol{k},\boldsymbol{l}}
			\label{eq:ct-orth}
		\end{equation}
	\end{lemma}
	\begin{proof}
		When restricting to $s_1\cdots s_N=1$ and taking the constant term, only terms of form $(\prod_{i=1}^N s_i)^{h}$ survive. In other words, this term is non-zero if and only if there exists an integer $h$ such that
		$ b_{\sigma(i)}(\boldsymbol{k}) - b_{\tau(i)}(\boldsymbol{l}) = h $
		for all $1\leq i\leq N$. Summing over $i$ we have
		\begin{align*}
			Nh = \sum_{i=1}^N  b_{\sigma(i)}(\boldsymbol{k}) - \sum_{i=1}^N b_{\tau(i)}(\boldsymbol{l})=0. 
		\end{align*}
		Since for any $\boldsymbol{k} \in L_N$, we have $\sum_{j=1}^N  b_{j}(\boldsymbol{k}) = \sum_{j=1}^N \left(Nk_j-j+1/2 \right)  =  - \frac{N^2}{2}$.
		
		Therefore $h$ must be 0 and we have $b_{\sigma(i)}(\boldsymbol{k}) = b_{\tau(i)}(\boldsymbol{l})$ for all $1\leq i\leq N$, which is equivalent to
		\[ k_{\sigma(i)} N - \sigma(i) = l_{\tau(i)} N - \tau(i). \]
		Notice that $1\leq \sigma(i), \tau(i) \leq N$, so this is equivalent to $\sigma = \tau$ and $\boldsymbol{k}= \boldsymbol{l}$.
	\end{proof}
	
	\begin{theorem}[=First Part of Theorem \ref{thm:main1}]
		The unflavored \(SU(N)_{-2N}\) half-index $\Ihalf^{SU(N)_{-2N}}(q)$ coincides with the generating function of $N$-core partitions \eqref{eq:N-core generating} after setting $Q=q^2$, i.e.,
		\begin{equation}
			\Ihalf^{SU(N)_{-2N}}(q)
			=
			\sum_{\lambda\in\cP_{N\text{-core}}}q^{2|\lambda|}
			=
			\prod_{m=1}^{\infty}
			\frac{(1-q^{2Nm})^N}{1-q^{2m}}.
		\end{equation}
	\end{theorem}
	\begin{proof}
		Combining Proposition~\ref{prop: trace-eq-Delta}, Lemma~\ref{lemma:key} and Lemma~\ref{lemma:ct-orth},
		we have
		\begin{align*}
			\Ihalf^{SU(N)_{-2N}}(q)
			=\frac1{N!}\CT_{s_1\cdots s_N=1}
			T(\boldsymbol s;q)
			T(\boldsymbol s^{-1};q) 
			= \frac{|\fS_N|}{N!} \sum_{\boldsymbol{k} \in L_N } q^{2d(\boldsymbol k)} = \sum_{\lambda\in\cP_{N\text{-core}}}q^{2|\lambda|}.
		\end{align*}
	\end{proof}
	
	\subsection{$SU(N)_{-2N}$ half-indices with Wilson line insertions}{\label{sec:Wilson-2N}}
	In this subsection,
	we study the $SU(N)_{-2N}$ half-indices with Wilson line insertions.
	
	Let $P(\boldsymbol{s})$ be a Laurent polynomial in $s_1, \dots, s_N$. We define the following correlator for the $SU(N)_{-2N}$ half-index: 
	\begin{equation}
		\label{eq:def-poly-insertion}
		\begin{aligned}
			\langle P \rangle^{SU(N)_{-2N}} &:= \frac{1}{N!} \CT_{s_1\cdots s_N=1} P(\boldsymbol{s}) \Delta_{N}(\boldsymbol s;q)
			\Delta_{N}(\boldsymbol s^{-1};q) \\ 
			&\ = \frac{1}{N!} \CT_{s_1\cdots s_N=1} P(\boldsymbol{s}) T(\boldsymbol s;q)
			T(\boldsymbol s^{-1};q).
		\end{aligned}
	\end{equation}
	In particular, $\langle 1 \rangle^{SU(N)_{-2N}} =\Ihalf^{SU(N)_{-2N}}(q)$ is the unflavored $SU(N)_{-2N}$-half index. Let $p_r(\boldsymbol{s}) = \sum_{i=1}^N (s_i)^r$ be the $r$-th power-sum symmetric polynomial. The $SU(N)_{-2N}$ half-index with Wilson line insertions is defined by the following correlator:
	\begin{equation}
		\label{eq:def-Wilson-insertion}
		\cW_{2N,\boldsymbol{r}}(q) = \left\langle \prod_{a=1}^m p_{r_a}(\boldsymbol{s}) \right\rangle^{SU(N)_{-2N}}
	\end{equation}
	where $\boldsymbol{r}= (r_1,...,r_m)$ is a tuple of integers. 
	
	For $\boldsymbol{r}= (r_1,...,r_m)$, let $R= \sum_{a=1}^m r_a$. If $N$ divides $R$, for a map $\beta : \{1,...,m\}\rightarrow \{1,...,N\}$, we denote
	\begin{align*}
		R_j(\beta) = \sum_{a: \beta(a)=j}  r_a, \qquad
		w_{\beta}(j) = -\frac{R}{N}+R_j(\beta) +j \ (\operatorname{mod} N).
	\end{align*}
	Each $w_\beta(j)$ is taken to be the unique representative in $\{1,\dots,N\}$ of the displayed residue class.  We call $\beta$ \emph{admissible} if $w_{\beta}$ is a permutation. For each assignment $\beta$, we define
	\begin{align*}
		c_j(\beta) &= \frac{ \frac{R}{N}-R_j(\beta) -j + w_{\beta}(j)}{N}, \\
		C_{\beta} &= \sum_{j=1}^N ( \frac{N c_j(\beta)^2}{2} - w_{\beta}(j) c_j(\beta) ).
	\end{align*}
	If $\beta$ is admissible, $\mathbf{c} = (c_j(\beta))_{j=1}^N$ is an element of $L_N$ and $C_\beta = d(\mathbf{c}')$ is the size of an $N$-core partition, where $\mathbf{c}'\in L_N$ is a reordering of $\mathbf{c}$ via $c'_j = c_{w_\beta^{-1}(j)}$.
	
	We have the following description of Wilson correlators:
	\begin{proposition}
		\label{prop:Wil-2N}
		Let $\boldsymbol{r}= (r_1,...,r_m)$ and $R= \sum_{a=1}^m r_a$. If $N$ does not divide $R$, then $\cW_{2N,\boldsymbol{r}}(q) = 0 $.
		If $N$ divides  $R$, then we have
		\begin{equation}
			\cW_{2N,\boldsymbol{r}}(q) = \sum_{\beta \in \{1,\dots,N\}^m} \operatorname{sgn}(w_\beta) q^{C_{\beta}} \sum_{\boldsymbol{k} \in L_N } q^{2d(\boldsymbol{k}) - \sum_{j=1}^N R_j(\beta) k_j }.
		\end{equation}
		Here we use the convention $\sgn(w_\beta) = 0$ if $w_\beta$ is not a permutation. So only admissible $\beta$ contributes to $\cW_{2N,\boldsymbol{r}}(q)$.
	\end{proposition}
	\begin{proof}
		Recall that we have
		\begin{equation*}
			T(\boldsymbol s;q) = \sum_{\boldsymbol{k}\in L_N } q^{d(\boldsymbol k)} \sum_{\sigma\in \fS_N} \operatorname{sgn}(\sigma) \prod_{i=1}^N s_i^{-b_{\sigma(i)}(\boldsymbol{k})}
		\end{equation*}
		where 
		\begin{align*}
			d(\boldsymbol k)
			=\frac N2\sum_{j=1}^Nk_j^2
			- \sum_{j=1}^N jk_j, \qquad
			b_j(\boldsymbol{k}) = k_j N - j + \frac{1}{2}.
		\end{align*}
		Use definition \eqref{eq:def-poly-insertion} and expansion \eqref{eq:T(s)-expansion} of $T(\bs;q)$, we have
		\begin{align*}
			\cW_{2N,\boldsymbol{r}}(q) 
			=  \frac1{N!} \sum_{\boldsymbol{k}, \boldsymbol{l}\in L_N } q^{d(\boldsymbol k)+d(\boldsymbol{l})} \CT_{s_1\cdots s_N=1}
			\Big(&  \sum_{\sigma, \tau\in \fS_N} \operatorname{sgn}(\sigma)\operatorname{sgn}(\tau)\\ 
			&\cdot\sum_{\beta \in \{1,\dots,N\}^m } \prod_{i=1}^N s_i^{-b_{\sigma(i)}(\boldsymbol{k}) + b_{\tau(i)}(\boldsymbol{l}) + R_i(\beta)} \Big).
		\end{align*}
		
		When taking the constant term, any surviving monomial must satisfy 
		\begin{equation}
			\label{eq:Wilson-power-for-i}
			-b_{\sigma(i)}(\boldsymbol{k}) + b_{\tau(i)}(\boldsymbol{l}) + R_i(\beta) = h
		\end{equation}
		for a fixed integer $h$ and $1\leq i\leq N$. Summing over $1\leq i\leq N$ implies
		\[ \sum_{i=1}^N b_{\tau(i)}(\boldsymbol{l}) - \sum_{i=1}^N b_{\sigma(i)}(\boldsymbol{k}) + \sum_{i=1}^N R_i(\beta) = R = hN. \]
		So we must have $N|R$; otherwise $\cW_{2N,\boldsymbol{r}}(q) = 0 $. In fact condition \eqref{eq:Wilson-power-for-i} also imposes restrictions on $\beta$. For any permutation $\sigma\in \fS_N$, let $\beta_{\sigma} = \sigma \circ \beta \in \{1,...,N\}^m$. Then
		\[ R_{i}(\beta) = \sum_{a: \sigma\circ \beta(a) = \sigma(i)} r_a = R_{\sigma(i)}(\beta_{\sigma}) \]
		and equation \eqref{eq:Wilson-power-for-i} is equivalent to
		\begin{equation}
			\label{eq:compatibility-condition}
			-b_{j}(\boldsymbol{k}) + b_{\tau\circ\sigma^{-1}(j)}(\boldsymbol{l}) + R_j(\beta_{\sigma}) = h,
		\end{equation}
		and hence, by definition \eqref{eq:def-b(k)} of $b_j(\bk)$ we have
		\begin{equation}
			( l_{\tau\circ\sigma^{-1}(j)} - k_j)N + j - \tau\circ\sigma^{-1}(j) + R_j(\beta_{\sigma}) = h
		\end{equation}
		for $j=1,\dots,N$. Therefore
		\begin{equation}
			\label{eq:relation-beta-permutation}
			w_{\beta_{\sigma}}(j) = -h+ R_j(\beta_{\sigma}) +j \ (\operatorname{mod} N) = \tau\circ\sigma^{-1}(j)
		\end{equation}
		implies that $w_{\beta_{\sigma}}$ must be a permutation. And we have
		\begin{equation}
			\label{eq:relation-beta-kl}
			l_{w_{\beta_\sigma}(j)}- k_j= \frac{ h- R_j(\beta_{\sigma}) -j + w_{\beta_\sigma}(j) }{N} = c_j(\beta_\sigma).
		\end{equation}

		The compatibility conditions \eqref{eq:compatibility-condition}-\eqref{eq:relation-beta-kl} must be satisfied by each monomial which contributes after applying $\CT_{s_1\cdots s_N=1}$. Since $\sigma$ is a permutation, counting admissible $\beta_\sigma$ is the same as counting admissible $\beta$. Use these conditions and change the order of summations, we obtain
		\begin{equation*}
				\cW_{2N,\boldsymbol{r}}(q)
				= \frac{1}{N!} \sum_{ \sigma\in \fS_N } \sum_{\beta \ \text{admissible}} \operatorname{sgn}(w_{\beta}\circ \sigma) \operatorname{sgn}(\sigma) \sum_{\bk\in L_N}  q^{d(\boldsymbol k)+d(\boldsymbol{l}(\bk,\beta))}.
		\end{equation*}
		The summation of $\operatorname{sgn}(w_{\beta}\circ \sigma) \operatorname{sgn}(\sigma)$ over $\fS_N$ is exactly $N! \operatorname{sgn}(w_{\beta})$. Use \eqref{eq:relation-beta-kl}, a direct computation shows that $d(\bl) = d(\bk) -  \sum_{j=1}^N R_j(\beta) k_j + C_\beta$, which implies
		\begin{align*}
			\cW_{2N,\boldsymbol{r}}(q)
			&= \sum_{\beta } \operatorname{sgn}(w_{\beta})  q^{C_\beta} \sum_{\boldsymbol{k} \in L_N}   q^{2d(\boldsymbol{k}) -  \sum_{j=1}^N R_j(\beta) k_j }.
		\end{align*}
	\end{proof}
	
	In the remaining part of this subsection, we will relate $\cW_{2N,\boldsymbol{r}}(q)$ to multi-point functions of $N$-core partitions. See \cite{Yang} for computations of multi-point functions of $N$-core partitions. Recall that the $m$-point function of $N$-core partitions is defined by
	\begin{equation}
		\tilde{F}_N(Q;z_1,...,z_m) = \sum_{\lambda\in\cP_{N\text{-core}}} Q^{|\lambda|} \prod_{j=1}^m \sum_{i\geq 1} z_j^{\lambda_i -i + \frac{1}{2}}.
	\end{equation}
	
	\begin{lemma}
		We have
		\begin{equation}
			\tilde{F}_N(Q;z_1,...,z_m) = \frac{ \sum_{\lambda\in\cP_{N\text{-core}}} Q^{|\lambda|} \prod_{j=1}^m \sum_{i=1}^N z_j^{b_i(\lambda)} }{\prod_{j=1}^m  (1 - z_j^{-N}) }
		\end{equation}
		where $b_i(\lambda) = b_i(\boldsymbol{k}) = Nk_i -i+ 1/2$ for $\boldsymbol{k} = (k_1,...,k_N)$ corresponding to $\lambda$.
	\end{lemma}
	\begin{proof}
		It suffices to prove the following equality:
		\begin{equation}
			\label{eq:sumoverMaya}
			\frac{ \sum_{i=1}^N z^{b_i(\lambda)} }{  1 - z^{-N} } = \sum_{i\geq 1} z^{\lambda_i -i + 1/2}
		\end{equation}
		for a fixed $N$-core partition $\lambda$ and parameter $z$. The right hand side is a sum of powers of $z$ over the Maya set of $\lambda$. We can rewrite the summation by first summing over each residue class $i\ (\text{mod}\ N)$ and then summing over $i=1,...,N$. Over each residue class, since the Maya set of an $N$-core $\lambda$ is flush, the summation becomes
		\begin{align*}
			\sum_{r=0}^\infty z^{b_i(\lambda)-rN} = \frac{z^{b_i(\lambda)}}{1- z^{-N}}.
		\end{align*} 
		Then summing over $i=1,...,N$ gives the left-hand side of (\ref{eq:sumoverMaya}).
	\end{proof}
	
	Define the following modified $m$-point function of $N$-core partitions:
	\begin{equation}
		G_N(Q;z_1,...,z_m) = \sum_{\lambda\in\cP_{N\text{-core}}} Q^{|\lambda|} \prod_{j=1}^m \sum_{i=1}^N z_j^{b_i(\lambda)} = \sum_{\boldsymbol{k}\in L_N} Q^{d(\boldsymbol{k})} \prod_{j=1}^m \sum_{i=1}^N z_j^{b_i(\boldsymbol{k})},
	\end{equation}
	which is related to $\tilde{F}_N$ via
	\begin{equation}
		\label{eq:FG-relation}
		G_N(Q;z_1,...,z_m) = \prod_{j=1}^m  (1 - z_j^{-N}) \tilde{F}_N(Q;z_1,...,z_m).
	\end{equation}
	
	\begin{theorem}[=Theorem \ref{thm:main2}]
		\label{thm:n-point-Wilson}
		Let $\boldsymbol{r}= (r_1,...,r_m)$ and $R= \sum_{a=1}^m r_a$. If $N$ divides $R$,  we have 
		\begin{equation}
			\cW_{2N,\boldsymbol{r}}(q) = 
				\sum_{\ell \in (\Z/N\Z)^m} \hat{D}_{\ell}(q) G_N(q^2; q^{-r_1/N} \xi_N^{\ell_1},...,q^{-r_m/N} \xi_N^{\ell_m})
		\end{equation}
		where $\xi_N = e^{2\pi i/N}$ is a primitive $N$-th root of unity, $\hat{D}_\ell$ is the finite Fourier transform of $D_\beta$, which are defined as follows:
		\begin{align}
			D_{\beta}(q) &= \operatorname{sgn}(w_{\beta})  q^{C_\beta} \prod_{j=1}^m (q^{-r_j/N})^{\beta_j - 1/2}, \\
			\hat{D}_{\ell}(q) &= \frac{1}{N^m} \sum_{\beta} D_\beta(q) \xi_N^{\sum_{j=1}^m \ell_j(\beta_j-1/2)} \label{eq:def-Dhat},
		\end{align}
		where we fix representatives $\ell_j \in \{0,\dots,N-1\}$ in the Fourier sum.
	\end{theorem}
	\begin{proof}
		By Proposition \ref*{prop:Wil-2N} 
		\begin{align}
			\cW_{2N,\boldsymbol{r}}(q) = \sum_{\beta} \operatorname{sgn}(w_{\beta})  q^{C_{\beta}} \sum_{\boldsymbol{k} \in L_N } q^{2d(\boldsymbol{k}) - \sum_{j=1}^N R_j(\beta) k_j } .
		\end{align}
		To rewrite $q^{-\sum_{i=1}^N R_i(\beta)k_i}$, note that $k_{\beta(j)} = \frac{b_{\beta_j}(\bk)+\beta_j - \half}{N}$ for every $j\in \{1,\dots,m\}$. Thus
		\begin{equation}
				q^{-\sum_{i=1}^N R_i(\beta)k_i} = \prod_{j=1}^m q^{-r_j(b_{\beta_j}(\boldsymbol{k})+\beta_j-1/2)/N} = \prod_{j=1}^m (q^{-r_j/N})^{\beta_j-1/2} \prod_{j=1}^m (q^{-r_j/N})^{b_{\beta_j}(\boldsymbol{k})}.
		\end{equation}
		We package $\operatorname{sgn}(w_{\beta})  q^{C_\beta} \prod_{j=1}^m (q^{-r_j/N})^{\beta_j - 1/2}$ as $D_\beta(q)$:
		\begin{align}
			\label{eq:Wilson-D-expansion}
			\cW_{2N,\boldsymbol{r}}(q)  &= \sum_{\boldsymbol{k} \in L_N } q^{2d(\boldsymbol{k})} \sum_{\beta} D_{\beta}(q) \prod_{j=1}^m (q^{-r_j/N})^{b_{\beta_j}(\boldsymbol{k})}.
		\end{align}
		To make it exactly a linear combination of $m$-point functions of $N$-core partitions, apply the inverse Fourier transform
		\begin{equation}
			D_{\beta} = \sum_{\ell \in (\Z/N\Z)^m} \hat{D}_\ell \xi_N^{-\sum_{j=1}^m \ell_j (\beta_j-1/2)}.
		\end{equation}
		Summing over $\beta$, we have
			\begin{align*}
				\sum_{\beta} D_\beta \prod_{j=1}^m (q^{-r_j/N})^{b_{\beta_j}(\boldsymbol{k})} &= \sum_{\beta} \sum_{\ell} \hat{D}_\ell \xi_N^{-\sum_{j=1}^m \ell_j (\beta_j-1/2)} \prod_{j=1}^m (q^{-r_j/N})^{b_{\beta_j}(\boldsymbol{k})} \\
				&= \sum_{\ell} \hat{D}_\ell  \prod_{j=1}^m \sum_{i=1}^N  (q^{-r_j/N} \xi_N^{\ell_j})^{b_{i}(\boldsymbol{k})} .
			\end{align*}
		Substituting this back to \eqref{eq:Wilson-D-expansion} gives the desired expression as a linear combination of $m$-point functions of $N$-core partitions
		\begin{align*}
			\cW_{2N,\boldsymbol{r}}(q) 
			&= \sum_{\ell } \hat{D}_{\ell}(q) G_N(q^2; q^{-r_1/N} \xi_N^{\ell_1},...,q^{-r_m/N} \xi_N^{\ell_m}).
		\end{align*}
	\end{proof}
	
	Using the closed formula for the $m$-point function of $N$-core partitions in \cite{Yang}, we can compute $SU(N)_{-2N}$ half-index with arbitrary Wilson line insertions. In particular, the half-index with single insertion has following clean expression.
	\begin{corollary}[=Second Part of Theorem \ref{thm:main1}]
		For $\br = r = hN$, we have
		\begin{equation}
			\label{eq:single-Wilson}
			\cW_{2N,hN}(q) = D_h(q) G_N(q^2;q^{-h})
		\end{equation}
		where $D_h(q) = (-1)^{(N-1)h} q^{h(Nh-N-h)/2}$. This is equivalent to the conjectured formula (2.52)-(2.53) in \cite{OkazakiSmith2026}.
	\end{corollary}
	\begin{proof}
		Let $m=1$. Then $\beta \in \{1,...,N\}$ is just an integer. We have $R_j(\beta) = Nh\delta_{j,\beta}$, $w_{\beta}(j) = -h+j (\text{mod}\ N) =: w_j$ which is independent of $\beta$ and always a permutation, and $ \operatorname{sgn}(w_\beta) = (-1)^{(N-1)h}$. Then $c_j(\beta) = (h-j+w_j)/N - h\delta_{j,\beta}$ and $C_{\beta} = \frac{h}{2} ((N-1)h-N-1) + h\beta$.
		Next we compute $D_{\beta}(q)$:
		\begin{align*}
			D_{\beta}(q) = \operatorname{sgn}(w_{\beta}) q^{C_\beta}  (q^{-h})^{\beta - 1/2} 
			= (-1)^{(N-1)h} q^{h(Nh-N-h)/2}
		\end{align*}
		which is also independent of $\beta$, so we denote it by $D_h(q)$. Therefore the finite Fourier transform $\hat{D}_{\ell}(q) = D_h(q)$ if $\ell=0$ and $\hat{D}_{\ell}(q) = 0$ otherwise. Applying Theorem \ref{thm:n-point-Wilson} gives equation (\ref{eq:single-Wilson}). Using equation (5.4) in \cite{Yang}, which supplies a closed formula for the one-point function, we obtain
		\begin{align}
			G_N(Q;z) 
			&= \left( NZ_N(Q) z^{-N+1/2}\right) \prod_{a=1}^{N-1} \frac{\theta(z\xi_N^a;Q)}{\theta(\xi_N^a;Q)}. 
		\end{align}
		Let $F_N(Q;z)$ be the normalized function in \cite{Yang}.  We have $\tilde{F}_N(Q;z) = Z_N(Q)F_N(Q;z)$ and $G_N(Q;z) = Z_N(Q)(1-z^{-N})F_N(Q;z)$. The theta conventions are related by $\vartheta(z;Q) = -z^{-1/2} \theta(z;Q)/(Q;Q)_\infty^2$.
		
		In particular, we have
		\begin{align}
			G_N(q^2;1) = NZ_N(q^2) = N \frac{(q^{2N};q^{2N})_\infty^N}{(q^2;q^2)_\infty},
		\end{align}
		and
		\begin{align}
			G_N(q^2;q) 
			&=   q^{-N+1/2} \frac{(q^{2N};q^{2N})_\infty^{N-4} (q^N;q^{N})_\infty^2 (q^{2};q^{2})_\infty^3}{ (q;q)_\infty^2 }. 
		\end{align}
		
		In fact, we can use the identity of theta functions $\theta(zQ;Q) = (-z)^{-1} \theta(z;Q)$ to reduce $G_N(q^2;q^{-h})$ to these two special cases above. Applying this identity gives
		\begin{align*}
			\frac{G_N(Q;Q^mz)}{G_N(Q;z)} = Q^{m(-N+1/2)-m(m-1)(N-1)/2} z^{-m(N-1)}.
		\end{align*}
		
		Let $Q=q^2, z=q^{-h}$. To match the eta function form in \cite{OkazakiSmith2026}, recall that $\eta(n\tau) = q^{n/24} (q^n;q^n)_\infty$. If $h=2k$, we have
		\begin{align*}
			G_N(q^2;q^{-2k}) &= q^{k(2N-1)-k(k+1)(N-1)} G_N(q^2;1).
		\end{align*}
		Rewriting the expression in terms of eta functions gives:
		\begin{align}
			\cW_{2N,2Nk}(q) 
			&= N q^{(N-1)k^2 - (N^2-1)/12}  \frac{\eta(2N\tau)^N}{\eta(2\tau)}. 
		\end{align}
		Replacing $k$ by $k+1$ in this expression reproduces the conjectural formula (2.53) of \cite{OkazakiSmith2026}.
		
		Similarly for $h=2k+1$, we have  $G_N(q^2;q^{-2k-1}) = q^{(k+1)(2N-1)-(k+1)^2(N-1)} G_N(q^2;q)$. 
		Rewriting it in terms of eta functions proves the conjectural formula (2.52) in \cite{OkazakiSmith2026}:
		\begin{align}
			\cW_{2N,2Nk+N}(q) 
			&=  (-1)^{N+1}q^{(N-1)k(k+1)-(N-1)(N-2)/12} \frac{\eta(2\tau)^3 \eta(N\tau)^2 \eta(2N\tau)^{N-4}}
			{\eta(\tau)^2}.
		\end{align}
	\end{proof}
	
	\section{$SU(N)_{-2N-1}$ half-indices}\label{sec:2N_1-case}
	In this section, we study the $SU(N)_{-2N-1}$ half-index and its Wilson correlators. 
%	The main difference is that instead of having a symmetric product $\Delta_N(\boldsymbol s;q)\Delta_N(\boldsymbol s^{-1};q)$, we have $ \Delta_{N+1}(\boldsymbol s,x;q) \Delta_{N}(\boldsymbol s^{-1};q)$ with an extra parameter $x$. The proof still relies on the connection between $\Delta_N(\boldsymbol s;q)$ and its expansion in terms of Maya sets via $T(\bs;q)$. 
	\subsection{$SU(N)_{-2N-1}$ half-index without insertion}
	Consider the following flavored\\ $SU(N)_{-2N-1}$ half-index defined by
	\begin{equation}
		\Ihalf^{SU(N)_{-2N-1}}(x;q) = \frac{(q;q)_{\infty}^{2(N-1)}}{N!} \CT_{s_1\cdots s_N=1}
		\prod_{i\ne j}
		(\frac{s_i}{s_j};q)_\infty
		(q\frac{s_i}{s_j};q)_\infty \prod_{i=1}^N \theta(\frac{s_i}{x}; q).
	\end{equation}
	By the definition of $\Delta_N(\boldsymbol{s};q)$ in (\ref{eq:Delta-definition}), we have
	\begin{equation}
		\Delta_{N+1}(\boldsymbol s,x;q)
		= (q;q)_{\infty} x^N \Delta_N(\boldsymbol s;q) \prod_{i=1}^N \theta(s_i/x;q).
		\label{eq:rank-raising}
	\end{equation}
	Then the $SU(N)_{-2N-1}$ half-index may be expressed as
	\begin{equation}
		\label{eq:halfindex-to-delta}
		\Ihalf^{SU(N)_{-2N-1}}(x;q) = \frac{x^{-N}}{N! (q;q)_{\infty}} \CT_{s_1\cdots s_N=1} \Delta_{N+1}(\boldsymbol s,x;q) \Delta_{N}(\boldsymbol s^{-1};q).
	\end{equation}
	
	Before we prove Theorem \ref{thm:2N-1-halfindex}, we need the following lemma:
	\begin{lemma}
		\label{lemma:S_N}
		Let $\boldsymbol{m} \in L_N$, $\pi \in \fS_N$, and $\boldsymbol{k} = \boldsymbol{k}(\boldsymbol{m},\pi)$ be defined by
		\begin{equation*}
			k_j = m_j(N+1) - j + \pi(j). 
		\end{equation*}
		Then we have
		\begin{equation}
			\sum_{\pi\in \fS_N} \operatorname{sgn}(\pi) \sum_{\boldsymbol{m} \in L_N} Q^{\frac{d(\bk(\boldsymbol m, \pi))}{N+1}} = (Q;Q)^{N-1}_\infty.
			\label{eq:empty-S_N}
		\end{equation}
	\end{lemma}
	\begin{proof}
		This equation is obtained by evaluating $\Delta_{N}(\boldsymbol{s};q)$ at $s_j = Q^{-j}$ and $q = Q^{N+1}$. By definition we have
		\begin{align*}
			\Delta_{N}(Q^{-1},...,Q^{-N};Q^{N+1}) &=  (Q^{N+1};Q^{N+1})_\infty^{N-1} \prod_{i<j} Q^{-j} \theta(Q^{j-i};Q^{N+1}) \\
			&= Q^{-N(N+1)(N-1)/3} (Q^{N+1};Q^{N+1})_\infty^{N-1} \prod_{r=1}^{N} (Q^r;Q^{N+1})_\infty^{N-1}.
		\end{align*}
		We use the following identity of Pochhammer symbols:
		\begin{align*}
			(Q;Q)_\infty =  \prod_{r=1}^{N+1} (Q^r;Q^{N+1})_\infty = (Q^{N+1};Q^{N+1})_\infty \prod_{r=1}^{N} (Q^r;Q^{N+1})_\infty.
		\end{align*}
		It follows that
		\begin{align*}
			\Delta_{N}(Q^{-1},...,Q^{-N};Q^{N+1})
			&= Q^{-N(N+1)(N-1)/3} (Q;Q)_\infty^{N-1}.
		\end{align*}
		
		On the other hand, equation \eqref{eq:Delta-expansion} gives
		\begin{align*}
			\Delta_{N}(Q^{-1},...,Q^{-N};Q^{N+1}) &= \sum_{\boldsymbol{m}\in L_N} Q^{(N+1) d(\boldsymbol{m})} \sum_{\sigma \in \fS_N} \operatorname{sgn}(\sigma) \prod_{i=1}^N Q^{i\left(b_{\sigma(i)}(\boldsymbol{m})+1/2\right)} \\
			&=\sum_{\pi \in \fS_N} \operatorname{sgn}(\pi) \sum_{\boldsymbol{m}\in L_N} Q^{(N+1) d(\boldsymbol{m})+ \sum_{j=1}^N \pi(j)\left(b_{j}(\boldsymbol{m})+1/2\right)}. 
		\end{align*}
		So it suffices to show
		\begin{equation*}
			\frac{d(\bk(\boldsymbol m, \pi))}{N+1} = N(N+1)(N-1)/3 + (N+1) d(\boldsymbol{m})+ \sum_{j=1}^N \pi(j)\left(b_{j}(\boldsymbol{m})+1/2\right),
		\end{equation*}
		which is easy to check by definition.
	\end{proof}

	Now we give a description of the flavored $SU(N)_{-2N-1}$ half-index. The physical unflavored index in \cite{OkazakiSmith2026} is obtained by taking $x = q^{-\half}$.  
	\begin{theorem}[=First Part of Theorem \ref{thm:main3}]
		\label{thm:2N-1-halfindex}
		The flavored $SU(N)_{-2N-1}$ half-index has the following form:
		\begin{equation}
			\label{eq:flavor-index-2N-1}
			\Ihalf^{SU(N)_{-2N-1}}(x;q) = \frac{(q^{2N+1};q^{2N+1})_{\infty}^{N-1} (q^N;q^N)_{\infty}}{(q;q)_{\infty}} \theta\left((-1)^{N+1} x^{-N}; q^N\right).
		\end{equation}
	\end{theorem}
	\begin{proof}
		By \eqref{eq:Delta-expansion}   we have
		\begin{equation}
			\begin{aligned}
				\Delta_N (\boldsymbol s^{-1};q) &= \sum_{\boldsymbol{k}\in L_N } q^{d(\boldsymbol k)} \sum_{\sigma\in \fS_N} \operatorname{sgn}(\sigma) \prod_{i=1}^N s_i^{b_{\sigma(i)}(\boldsymbol{k})+1/2}, \\
				\Delta_{N+1} (\boldsymbol s,x;q) &= \sum_{\boldsymbol{l}\in L_{N+1} } q^{d(\boldsymbol l)} \sum_{\tau \in \fS_{N+1}} \operatorname{sgn}(\tau) x^{-b_{\tau(N+1)}(\boldsymbol{l})-1/2} \prod_{i=1}^N s_i^{-b_{\tau(i)}(\boldsymbol{l})-1/2}.
			\end{aligned}
		\end{equation}
		Each monomial in $\Delta_{N+1}(\boldsymbol s,x;q) \Delta_{N}(\boldsymbol s^{-1};q)$ surviving $\CT_{s_1\cdots s_N=1}$ must satisfy
		\begin{equation}
			\label{eq:adj-relation-b}
			b_{\sigma(i)}(\boldsymbol{k}) -  b_{\tau(i)}(\boldsymbol{l}) = h
		\end{equation}
		for a fixed integer $h$ and all $1\leq i\leq N$. Summing over $i$ we have
		\begin{align*}
			Nh = \sum_{i=1}^N \left( b_{\sigma(i)}(\boldsymbol{k}) -  b_{\tau(i)}(\boldsymbol{l}) \right) 
			= \sum_{i=1}^N  b_{\sigma(i)}(\boldsymbol{k}) -  \sum_{i=1}^{N+1}b_{\tau(i)}(\boldsymbol{l}) + b_{\tau(N+1)}(\boldsymbol{l}).
		\end{align*}
		The sums of $b_j$ over all runners are independent of $\bk$ and $\bl$ as
		\begin{align*}
			\sum_{i=1}^N b_{\sigma(i)}(\boldsymbol{k}) = -\frac{N^2}{2}, \qquad
			\sum_{i=1}^{N+1} b_{\tau(i)}(\boldsymbol{l}) = -\frac{(N+1)^2}{2}.
		\end{align*}
		This gives a restriction on the powers of the extra parameter $x$:
		\begin{equation}
			b_{\tau(N+1)}(\boldsymbol{l}) = Nh - N - 1/2.
		\end{equation}
		Applying equation (\ref{eq:adj-relation-b}) then gives
		\begin{align*}
			\sum_{j=1}^{N+1} b_j(\boldsymbol{l})^2 
			&= \sum_{j=1}^N b_j(\boldsymbol{k})^2 + N^2h+ Nh^2 +(Nh-N-1/2)^2.
		\end{align*}
		Recall that by \eqref{eq:core-size} and \eqref{eq:def-b(k)}, we can write $d(\bk)$ as $$d(\boldsymbol{k}) = \frac{1}{2N} \left( \sum_{j=1}^N b_j(\boldsymbol{k})^2 - \sum_{j=1}^N (j-1/2)^2 \right),$$  
		therefore we have
		\begin{align*}
			d(\boldsymbol{l}) = \frac{1}{2(N+1)} \sum_{j=1}^{N+1} \left( b_j(\boldsymbol{l})^2 - (j-1/2)^2 \right)  = \frac{N}{N+1}d(\boldsymbol{k}) + \frac{Nh(h-1)}{2}.
		\end{align*}
		We need to sum over all $h, \boldsymbol{k}, \boldsymbol{l}, \sigma,\tau$ satisfying (\ref{eq:adj-relation-b}). This condition is saying that the set $\{ b_1(\boldsymbol{l})-1/2,...,b_{N+1}(\boldsymbol{l})-1/2 \}$ is exactly $\{b_1(\boldsymbol{k})-1/2-h,...,b_N(\boldsymbol{k})-1/2-h,Nh-N-1\}$. This set is a complete residue system modulo $N+1$, and so is its translate by $h$, namely $\{b_1(\boldsymbol{k})-1/2,...,b_N(\boldsymbol{k})-1/2,Nh+h-N-1\}$. This implies that 
		\begin{equation}
			\{ k_j + j \!\! \pmod{N+1}: 1\leq j\leq N \} = \{1,...,N\}.
		\end{equation}
		Then $k_j$ can be written as
		\begin{equation}
			\label{eq:kj-mod-N+1}
			k_j = m_j (N+1) - j + \pi(j) 
		\end{equation}
		for some $\boldsymbol{m} = (m_1,...,m_N) \in \Z^N$ and $\pi \in \fS_N$. In fact, $\sum_{j=1}^N k_j =0$ also implies $\sum_{j=1}^N m_j =0$, i.e. $\boldsymbol{m} \in L_N$. Conversely, for a fixed $h$, any $\boldsymbol{k}$ of the form \eqref{eq:kj-mod-N+1} and any permutation $\sigma \in \fS_N$ uniquely determine $(\boldsymbol{l}, \tau)$ through (\ref{eq:adj-relation-b}). Moreover,  they satisfy  $\operatorname{sgn}(\sigma)\operatorname{sgn}(\tau) = (-1)^{Nh} \operatorname{sgn}(\pi)$.
		
		As a consequence, $\CT_{s_1\cdots s_N=1} \Delta_{N+1}(\boldsymbol s,x;q) \Delta_{N}(\boldsymbol s^{-1};q)$ can be computed by
		\begin{align*}
			&\CT_{s_1\cdots s_N=1} \Delta_{N+1}(\boldsymbol s,x;q) \Delta_{N}(\boldsymbol s^{-1};q) \\
			=& N! x^{N} \Big( \sum_{\pi\in \fS_N} \operatorname{sgn}(\pi) \sum_{\boldsymbol{m} \in L_N}q^{\frac{2N+1}{N+1}d(\bk(\boldsymbol m, \pi))}  \Big) \Big( \sum_{h\in \Z} (-1)^{Nh} q^{\frac{Nh(h-1)}{2}} x^{-Nh} \Big) .
		\end{align*}
		Setting $Q=q^{2N+1}$ and applying Lemma \ref{lemma:S_N}, we can compute what inside the first parentheses as
		\begin{align*}
			 \sum_{\pi\in \fS_N} \operatorname{sgn}(\pi) \sum_{\boldsymbol{m} \in L_N}q^{\frac{2N+1}{N+1}d(\bk(\boldsymbol m, \pi))} = (q^{2N+1}; q^{2N+1})^{N-1}_\infty.
		\end{align*}
		Applying Jacobi's triple product
		\begin{align*}
			(q;q)_\infty \theta(z;q) = \sum_{n\in \Z} (-1)^n q^{n(n-1)/2} z^n
		\end{align*}
		to the second parentheses gives
		\begin{align*}
			&\CT_{s_1\cdots s_N=1} \Delta_{N+1}(\boldsymbol s,x;q) \Delta_{N}(\boldsymbol s^{-1};q) \\
			=& N! x^{N}  (q^{2N+1};q^{2N+1})^{N-1}_{\infty}   (q^N;q^N)_{\infty} \theta\left( (-1)^{N+1} x^{-N};q^N \right). 
		\end{align*}
		Substituting this into (\ref{eq:halfindex-to-delta}) implies the desired formula 
		\begin{align*}
			\Ihalf^{SU(N)_{-2N-1}}(x;q)= \frac{ (q^{2N+1};q^{2N+1})^{N-1}_{\infty}  (q^N;q^N)_{\infty} \theta\left( (-1)^{N+1} x^{-N};q^N \right) }{ (q;q)_{\infty}}. 
		\end{align*}
	\end{proof}
	
	\begin{corollary}
		The unflavored specialization used in
		\cite{OkazakiSmith2026} is $x= q^{-1/2}$:
		\begin{equation}
			\label{eq:unflavored-specialization}
			\Ihalf^{SU(N)_{-2N-1}}(q^{-1/2};q)
			=\frac{(q^{2N+1};q^{2N+1})_\infty^{N-1}
				(q^N;q^N)_\infty}{(q;q)_\infty}
			\theta\!\left((-1)^{N+1}q^{N/2};q^N\right).
		\end{equation}
		This proves their conjectural formula (2.59) for the unflavored $SU(N)_{-2N-1}$ half-index.
	\end{corollary}
	\begin{proof}
		For odd \(N\), splitting an Euler product into its odd and even
		factors gives
		\begin{equation*}
			(q^N;q^N)_\infty\theta(q^{N/2};q^N)
			=\frac{(q^{N/2};q^{N/2})_\infty^2}
			{(q^N;q^N)_\infty}.
		\end{equation*}
		For even \(N\), the following elementary identities 
		\begin{equation*}
			(-Q;Q^2)_\infty
			=\frac{(Q^2;Q^4)_\infty}{(Q;Q^2)_\infty},
			\qquad
			(Q;Q)_\infty=(Q;Q^2)_\infty(Q^2;Q^2)_\infty
		\end{equation*}
		imply
		\begin{equation*}
			(q^N;q^N)_\infty\theta(-q^{N/2};q^N)
			=\frac{(q^N;q^N)_\infty^5}
			{(q^{N/2};q^{N/2})_\infty^2
				(q^{2N};q^{2N})_\infty^2}.
			\label{eq:even-theta-reduction}
		\end{equation*}
		Substitution in \eqref{eq:unflavored-specialization} therefore yields
		\begin{equation*}
			\Ihalf^{SU(N)_{-2N-1}}(q^{-1/2};q)
			=\begin{cases}
				\displaystyle
				\frac{(q^N;q^N)_\infty^5
					(q^{2N+1};q^{2N+1})_\infty^{N-1}}
				{(q;q)_\infty(q^{N/2};q^{N/2})_\infty^2
					(q^{2N};q^{2N})_\infty^2},&N\text{ even},\\[4mm]
				\displaystyle
				\frac{(q^{N/2};q^{N/2})_\infty^2
					(q^{2N+1};q^{2N+1})_\infty^{N-1}}
				{(q;q)_\infty(q^N;q^N)_\infty},&N\text{ odd}.
			\end{cases}
		\end{equation*}
		This is exactly (2.59) conjectured for
		\(SU(N)_{-2N-1}\) in \cite{OkazakiSmith2026}. 
	\end{proof}

	\subsection{$SU(N)_{-2N-1}$ half-index with Wilson line insertions}{\label{sec:Wilson-2N-1}} Here we briefly discuss the $SU(N)_{-2N-1}$ half-index with Wilson line insertions. Since the two alternating factors for the $SU(N)_{-2N-1}$ half-index is not symmetric as in $SU(N)_{-2N}$ case, $\cW_{2N+1,\boldsymbol{r}}(x;q)$ lacks a straightforward enumerative meaning. It would be interesting to give an enumerative explanation of it. Adding these polynomial insertions brings flexibility to choices of monomials when taking the constant term, making the resulting expression less compact than the formula without insertion.  However, we can still write down a formula for $\cW_{2N+1,\boldsymbol{r}}(x;q)$ as a generalization of Theorem \ref{thm:2N-1-halfindex} using the function $S_{N,\br}(q)$ defined below, which satisfies a recursion closely related to Zagier's recursion for Bloch-Okounkov's $m$-point functions \cite[Theorem~4, equation~(31)]{Zagier}.
	
	Let $\boldsymbol r=(r_1,\ldots,r_m)\in\Z^m$ and $R=\sum_{a=1}^m r_a$. We define the $SU(N)_{-2N-1}$ half-index with Wilson line insertions by
	\begin{align*}
		\cW_{2N+1,\boldsymbol{r}}(x;q)
		:=&\frac{(q;q)_\infty^{2(N-1)}}{N!}
		\CT_{s_1\cdots s_N=1}
		\prod_{a=1}^m p_{r_a}(\boldsymbol s) \\
		&\cdot \prod_{i\ne j}
		(s_i/s_j;q)_\infty(qs_i/s_j;q)_\infty
		\prod_{i=1}^N\theta(s_i/x;q).
	\end{align*}
	We may use the definition of $\Delta_{N}(\bs;q)$ and \eqref{eq:rank-raising} to write it as
	\begin{equation}
		\label{eq:def-2N+1-Wilson-Delta}
		\cW_{2N+1,\boldsymbol{r}}(x;q)
		=\frac{x^{-N}}{N!(q;q)_\infty}
		\CT_{s_1\cdots s_N=1}
		\prod_{a=1}^m p_{r_a}(\boldsymbol s) 
		\Delta_{N+1}(\boldsymbol s,x;q)
		\Delta_N(\boldsymbol s^{-1};q).
	\end{equation}
	
	Let $\beta$ and $R_j(\beta)$ be defined as in Section \ref{sec:Wilson-2N}. For a map $\beta$ and a permutation $\sigma\in \fS_N$, define
	\[ R_j(\beta,\sigma) = R_{\sigma^{-1}(j)}(\beta) = \sum_{a: \sigma(\beta(a)) = j} r_a. \]
	For \(\pi\in \fS_N\) and \(\boldsymbol m\in \Z^N\) satisfying $\sum m_j = -R$, let
	\begin{equation}
		k_j = k_j^{(\boldsymbol r,\beta)}(\boldsymbol m,\pi)
		=(N+1)m_j-j+\pi(j)+R + R_j(\beta,\sigma),
		\quad 1\leq j\leq N.
		\label{eq:multi-marked-k-parametrization}
	\end{equation}
	Then $\bk \in L_N$ and we define 
	\begin{equation}
		S_{N,\boldsymbol r}(q)
		=\sum_\beta\sum_{\pi\in \fS_N}\operatorname{sgn}(\pi)
		\sum_{\substack{\boldsymbol m\in \Z^N \\ \sum m_j = -R }}
		q^{E_{N,\boldsymbol r,\beta}(\boldsymbol m,\pi)}
		\label{eq:def-S(q)}
	\end{equation}
	where
	\begin{align*}
		E_{N,\boldsymbol r,\beta}(\boldsymbol m,\pi)
		:= &\frac{2N+1}{N+1}
		d\left(
		\boldsymbol k^{(\boldsymbol r,\beta)}(\boldsymbol m,\pi)
		\right) +\frac{1}{2(N+1)}
		\bigg(2\sum_{j=1}^N R_j(\beta,\sigma) b_j(\boldsymbol k^{(\boldsymbol r,\beta)}(\boldsymbol m,\pi))\\
		&+\sum_{j=1}^N R_j(\beta,\sigma)^2+R^2+(2N+1)R \bigg).
		%\label{eq:multi-residual-energy}
	\end{align*}
	Since $\sigma$ gives a bijection on the set of all maps via $\beta \mapsto \sigma\circ\beta$, the result after summing over all $\beta$ is independent of the choice of $\sigma$. In practice, we can simply take $\sigma= \mathrm{id}$. For the empty insertion, $S_{N,\emptyset}$ reduces to (\ref{eq:empty-S_N}) with $Q=q^{2N+1}$.
	
	The function $S_{N,\br}(q)$ has following recursion:
	\begin{proposition}\label{prop:S-recursion}
		Fix an $m$-tuple of integers $(r_1,\dots,r_m)$. Let $[m] = \{1,\dots,m\}$, $I\subseteq [m]$ and $I^c$ the complement of $I$. Denote $\br_I = (r_a)_{a\in I}$ the corresponding subsequence with index set $I$, and $R_I = \sum_{a\in I} r_a$. Then we have
		\begin{equation}
			\label{eq:recursion-S_Nr}
			\sum_{I\subseteq [m]} (-1)^{NR_{I}} q^{R_{I}} \theta(q^{R + R_{I^c}};q^{2N+1}) S_{N,\br_{I^c}} = 0.
		\end{equation}
	\end{proposition}
	\begin{proof}
		Denote each summand in the left-hand side of \eqref{eq:recursion-S_Nr} by $A_I$. Using definition of $S_{N,\br}$ and Jacobi's triple product
		\begin{align*}
			\theta(q^{R + R_{I^c}}; q^{2N+1}) = \frac{1}{(q^{2N+1}; q^{2N+1})_\infty} \sum_{h\in \Z} (-1)^h q^{h(h-1)(2N+1)/2 + h(R + R_{I^c})},
		\end{align*}
		we may expand $A_I$ as
		\begin{align*}
			A_I = \frac{1}{(q^{2N+1}; q^{2N+1})_\infty}\sum_{h\in \Z} \sum_{\beta : I^c \rightarrow [N]}  \sum_{\pi \in \fS_{N}} \sum_{\substack{\bm\in \Z^{N} \\ \sum m_j = -R_{I^c}}}  (-1)^{NR_{I} + h} \sgn(\pi) q^{\tilde{E}_I}
		\end{align*}
		where $\tilde{E}_I = R_{I} + h(h-1)(2N+1)/2 + h(R + R_{I^c}) + E_{N,\br_{I^c},\beta}(\bm,\pi)$. Let $j_h$ be the unique element in $[N]$ such that $j_h \equiv R+h \pmod{N}$. For any disjoint subsets $I, J$ of $[m]$, define
		\begin{align*}
			A_{I,J} = \frac{1}{(q^{2N+1}; q^{2N+1})_\infty}\sum_{h\in \Z} \sum_{ \substack{\beta : I^c \rightarrow [N] \\ \beta^{-1}(j_h) = J } }  \sum_{\pi \in \fS_{N}} \sum_{\substack{\bm\in \Z^{N} \\ \sum m_j = -R_{I^c}}}  (-1)^{NR_{I} + h} \sgn(\pi) q^{\tilde{E}_{IJ}}.
		\end{align*}
		Then $A_I = \sum_{J\subseteq I^c} A_{I,J}$.
		We are going to show that $A_{I,J} + A_{J,I} = 0$ then \eqref{eq:recursion-S_Nr} follows, since the left-hand side of \eqref{eq:recursion-S_Nr} is exactly $\half \sum_{I\cap J =\emptyset} (A_{I,J} + A_{J,I})$. 
		
		Each summand of $A_{I,J}$ is determined by a quadruple $(h,\beta,\pi,\bm)$. We can find the corresponding quadruple $(h',\beta',\pi',\bm')$ of $A_{J,I}$ which is uniquely determined by $(h,\beta,\pi,\bm)$ such that these two summands cancel each other. The construction is as follows: Let $\bk$ be the element of $L_N$ determined by equation \eqref{eq:multi-marked-k-parametrization}. Define
		\begin{equation}
			h' = -k_{j_h} + \frac{j_h - R - h}{N},
		\end{equation}
		which is an integer by definition of $j_h$. Let $\sigma\in \fS_N$ be the cyclic shift by $h'-h$, then $j_{h'} = \sigma(j_h)$. Define the map $\beta': J^c \rightarrow [N]$ by
		\begin{equation}
			\beta'(a) = \left\{\begin{matrix}
				j_{h'}, & a\in I, \\
				\sigma(\beta(a)), & a\in (I\cup J)^c.
			\end{matrix} \right.
		\end{equation}
		This guarantees $(\beta')^{-1}(j_{h'}) = I$, since $\beta(a)$ can never be $j_h$ if $a\in J^c$. Let $C = h'-h + R_J - R_I$. Define $\pi'$ and $\bm'$ by following relations:
		\begin{equation}
			\label{eq:def-pi'and m'}
			(N+1)m'_{\sigma(i)} + \pi'(\sigma(i)) = (N+1)(m_i - \frac{i - \sigma(i) + h'-h}{N}) + \pi(i) + C(1 + \delta_{i,j_h})
		\end{equation}
		for $1 \leq i \leq N$. To see this gives well-defined $\pi'$ and $\bm'$, first take above equation modulo $N+1$, which gives
		\begin{equation}
			\label{eq:def-pi'}
			\pi'(\sigma(i)) = \left\{\begin{matrix}
				\pi(i) + C  \pmod{N+1}, & i\neq j_h, \\
				C \pmod{N+1}, & i= j_h.
			\end{matrix} \right.
		\end{equation}
		Here we take the unique representative of each residue class in $[N]$. Since $\pi(j_h) \equiv -C \pmod{N+1}$ is an element of $[N]$, $\{\pi'(\sigma(i)): 1\leq i\leq N\} = [N]$ and $\pi'$ is indeed a permutation in $\fS_N$. Next we sum \eqref{eq:def-pi'and m'} over $i=1,\dots,N$. Since $\sum_i \pi'(\sigma(i)) = \sum_i \pi(i)$ and $\sum_i (i-\sigma(i)) = 0$, summing over $i$ gives
		\begin{equation}
			(N+1)\sum_{i} m'_{\sigma(i)} = (N+1)(\sum_i m_i - (h'-h)) + C(N+1). 
		\end{equation}
		Therefore $\sum_i m'_i = -R_{I^c} + R_J - R_I = - R_{J^c}$ which is exactly what we require for $A_J$. It is not hard to check that this transformation $(h,\beta,\pi,\bm) \mapsto (h',\beta',\pi',\bm')$ is an involution.
		
		What remains to be shown is that the summands determined from $(h,\beta,\pi,\bm) $ and $(h',\beta',\pi',\bm')$ cancel each other. The equality $\tilde{E}_{IJ}(h,\beta,\pi,\bm) = \tilde{E}_{JI}(h',\beta',\pi',\bm')$ can be verified by a direct computation. To see they have opposite signs, first by \eqref{eq:def-pi'}
		\begin{align*}
			\sgn(\pi') = (-1)^{1 + CN + (N-1)(h'-h)} \sgn(\pi).
		\end{align*}
		Then the entire sign comparison gives
		\begin{align*}
			\frac{(-1)^{NR_{J} + h'} \sgn(\pi')}{(-1)^{NR_{I} + h} \sgn(\pi)} = -1.
		\end{align*}
	\end{proof}
	
	\begin{remark}
		The recursion for $S_{N,\br}(q)$ resembles Zagier's recursion for Bloch-Okounkov's $m$-point functions \cite[Theorem~4, equation~(31)]{Zagier}. More precisely, our recursion \eqref{eq:recursion-S_Nr} admits a reformulation as a finite-difference analogue of Zagier's recursion, while taking certain limit recovers Zagier's formula. The explicit transformation between these two recursions will be treated elsewhere.
	\end{remark}
	
	We have following description for $\cW_{2N+1,\boldsymbol{r}}(x;q)$ in terms of $S_{N,\br}(q)$.
	\begin{theorem}[=Second Part of Theorem \ref{thm:main3}]
		\label{thm:direct-multi-insertion}
		For every finite tuple \(\boldsymbol r\in\Z^m\), we give a description of $\cW_{2N+1,\boldsymbol{r}}(x;q)$ in terms of $S_{N,\br}(q)$ and a theta function of $x$:
		\begin{equation}
				\cW_{2N+1,\boldsymbol{r}}(x;q)
				=\frac{(-1)^{NR}x^R(q^N;q^N)_\infty}{(q;q)_\infty}
				 S_{N,\boldsymbol r}(q)
				\theta\!\left((-1)^{N+1}q^{-R}x^{-N};q^N\right).
			\label{eq:multi-insertion-product-2N+1}
		\end{equation}
	\end{theorem}
	\begin{proof}
		This proof closely follows that of Theorem \ref{thm:2N-1-halfindex}. The only difference is the constant-term condition. The modified condition is
		\begin{equation}
			\label{eq:adj-wilson-relation-b}
			b_{\sigma(i)}(\boldsymbol{k}) -  b_{\tau(i)}(\boldsymbol{l}) + R_i(\beta) = h,
		\end{equation}
		so we have
		\begin{equation}
			b_{\tau(N+1)}(\boldsymbol{l}) = Nh - N - R - 1/2.
		\end{equation}
		This forces $k_j$ to have form (\ref{eq:multi-marked-k-parametrization}) and $d(\boldsymbol{l})$ to have form
		\begin{align*}
			d(\boldsymbol{l}) &= \frac{1}{2(N+1)} \sum_{j=1}^{N+1} \left( b_j(\boldsymbol{l})^2 - (j-1/2)^2 \right)  \\
			%&= \frac{1}{2(N+1)}  \left( \sum_{j=1}^N b_j(\boldsymbol{k})^2 + \sum_j 2b_j R_j(\beta,\sigma) + \sum_j R_j(\beta,\sigma)^2 + N^2h+ Nh^2 - 2hR +(Nh - N - R - 1/2)^2 - \sum_{j=1}^{N+1}(j-1/2)^2 \right)  \\
			&= \frac{N}{N+1}d(\boldsymbol{k}) + \frac{1}{2(N+1)}\big(\sum_j 2b_j(\bk) R_j(\beta,\sigma) + \sum_j R_j(\beta,\sigma)^2  \big)\\ 
			&\qquad+ \frac{Nh(h-1)}{2}  + \frac{R(R-1)}{2(N+1)} + (1-h)R.
		\end{align*}
		In fact, we define $E_{N,\boldsymbol r,\beta}(\boldsymbol m,\pi)$ such that
		\begin{align*}
			d(\bk) + d(\bl) = E_{N,\boldsymbol r,\beta}(\boldsymbol m,\pi) + \frac{Nh(h-1)}{2} - hR.
		\end{align*}
		Extend $\sigma,\pi \in \fS_N$ into $\tilde{\sigma},\tilde{\pi}\in \fS_{N+1}$ by fixing $N+1$. The residue condition from \eqref{eq:adj-wilson-relation-b} implies $\tau = T_{h+R}\circ \tilde{\pi}\circ \tilde{\sigma}$, where $T_{h+R}$ is the translation by $h+R$. Thus
		\begin{align*}
			\sgn(\sigma)\sgn(\tau) = (-1)^{N(h+R)} \sgn(\pi).
		\end{align*}
		
		Combining the above formulas together gives
		\begin{align*}
			\cW_{2N+1,\boldsymbol{r}}(x;q)
			&=\frac{x^{-N}}{N!(q;q)_\infty} \sum_{h\in \Z} \sum_{\substack{(\beta, \boldsymbol{k}, \boldsymbol{l}, \sigma,\tau) \\ \text{compatible} }} q^{d(\boldsymbol k)+d(\boldsymbol{l})}
			 x^{-Nh +N+R} \operatorname{sgn}(\sigma)\operatorname{sgn}(\tau)  \\
			%&=  \frac{x^{-N}}{N!(q;q)_\infty} \left( \sum_{\beta} \sum_{\pi\in S_N} \operatorname{sgn}(\pi) \sum_{\boldsymbol{m}\in L_N} q^{E_{N,\boldsymbol r,\beta}(\boldsymbol m,\pi)} \right)\\
			%&\quad \left(\sum_{h\in \Z} (-1)^{N(h+R)} x^{-Nh+N+R} q^{\frac{Nh(h-1)}{2} - hR}\right) \\
			&= \frac{(-1)^{NR} x^R (q^N;q^N)_\infty}{(q;q)_\infty} S_{N,\boldsymbol{r}}(q) \theta\left((-1)^{N+1} q^{-R} x^{-N};q^N\right).
		\end{align*}
	\end{proof}
	
	\begin{corollary}
		Consider single Wilson line insertion with $\br = r \in \Z$. If $2N+1$ doesn't divide $r$, then
		\begin{equation}
			\label{eq:single-2N+1-nondiv}
			\begin{aligned}
				\cW_{2N+1, r}(x;q) &= \frac{- q^r x^r (q^{2N+1};q^{2N+1})_\infty^{N-1} (q^N;q^N)_\infty}{(q;q)_\infty}\\ &\ \cdot \frac{\theta(q^r;q^{2N+1})}{\theta(q^{2r}; q^{2N+1})} \theta\left((-1)^{N+1} q^{-r} x^{-N};q^N\right).
			\end{aligned}
		\end{equation}
		If $r = (2N+1)k$ for some $k\in \Z$, then
		\begin{equation}
			\label{eq:single-2N+1-div}
			\begin{aligned}
				\cW_{2N+1, (2N+1)k}(x;q) &= N(-1)^k q^{\frac{(2N-1)k^2+k}{2}} x^k \frac{(q^{2N+1};q^{2N+1})_\infty^{N-1} (q^N;q^N)_\infty}{(q;q)_\infty}\\ &\qquad \cdot \theta\left((-1)^{N+1} q^{-k} x^{-N};q^N\right).
			\end{aligned}
		\end{equation}
	\end{corollary}
	\begin{proof}
		Taking  $m=1$ in Proposition~\ref{prop:S-recursion} gives
		\begin{align*}
			\theta(q^{2r};q^{2N+1})S_{N,r} + (-1)^{Nr} q^r \theta(q^r;q^{2N+1}) S_{N,\emptyset} = 0.
		\end{align*}
		If $2N+1$ divides $r$, then $\theta(q^{2r};q^{2N+1}) = 0$ and we need to compute from a different way. Assume $2N+1$ doesn't divide $r$, then 
		\begin{align*}
			S_{N,r}(q) = (-1)^{Nr+1} q^r \frac{(q^{2N+1};q^{2N+1})_\infty^{N-1}\theta(q^r;q^{2N+1})}{\theta(q^{2r}; q^{2N+1})}.
		\end{align*}
		Substituting this into \eqref{eq:multi-insertion-product-2N+1} gives \eqref{eq:single-2N+1-nondiv}. Now suppose $r = (2N+1)k$, use definition \eqref{eq:def-2N+1-Wilson-Delta}, which gives
		\begin{equation*}
			\cW_{2N+1, r}(x;q)
			=\frac{x^{-N}}{N!(q;q)_\infty}
			\CT_{s_1\cdots s_N=1}
			p_{r}(\boldsymbol s) 
			\Delta_{N+1}(\boldsymbol s,x;q)
			\Delta_N(\boldsymbol s^{-1};q).
		\end{equation*}
		We need following property of $T(\bs;q)$ which follows from \cite[(4.3)]{Yang}:
		\begin{equation}
			T(qs_1,\dots,s_N;q) = (-1)^{N-1} q^{\half} \frac{s_1\cdots s_N}{s_1^N} T(\bs;q).
		\end{equation}
		Using $T(\boldsymbol s;q) 
		= \prod_{i=1}^N  s_i^{1/2}   \cdot \Delta_N(\boldsymbol s;q)$ and above property, we have
		\begin{equation}
			\label{eq: Delta-scaling}
			\Delta_{N}(q^ms_1,\dots,s_N;q) = (-1)^{(N-1)m} q^{-m(m-1)(N-1)/2} (\frac{s_1\cdots s_N}{s_1^N})^m \Delta_N(\boldsymbol s;q).
		\end{equation}
		Consider following change of variables:
		\begin{align*}
			x' = q^{\frac{k}{N}}x,\qquad s_1' = q^{-\frac{N-1}{N}k}s_1,\qquad s_i' = q^{\frac{k}{N}} s_i,\ 2\leq i\leq N.
		\end{align*}
		This change of variables preserves condition $\prod_{i=1}^N s_i' =\prod_{i=1}^N s_i =1$. Using \eqref{eq: Delta-scaling} and homogeneity property $\Delta_{N}(c\bs;q) = c^{N(N-1)/2} \Delta_{N}(\bs;q)$, we obtain 
		\begin{align*}
			\Delta_{N+1}(\bs', x';q) &= (-1)^{Nk} q^{\frac{k-Nk^2}{2}} x^{-k} s_1^{(N+1)k} \Delta_{N+1}(\bs, x;q), \\
			\Delta_{N}((\bs')^{-1};q) &= (-1)^{(N-1)k} q^{-\frac{(N-1)k^2}{2}} s_1^{Nk} \Delta_{N}(\bs^{-1};q).
		\end{align*}
		Taking the product gives
		\begin{equation}
			\label{eq:change-variable-product}
			\begin{aligned}
				\Delta_{N+1}(\bs', x';q)\Delta_{N}((\bs')^{-1};q) &= (-1)^k q^{-\frac{(2N-1)k^2-k}{2}} x^{-k} s_1^{(2N+1)k}\\ 
				&\cdot \Delta_{N+1}(\bs, x;q)\Delta_{N}(\bs^{-1};q).
			\end{aligned}
		\end{equation}
		Apply $\frac{x^{-N}}{N!(q;q)_\infty}
		\CT_{s_1\cdots s_N=1}$ to both sides of \eqref{eq:change-variable-product}. Since taking $\CT_{s_1\cdots s_N=1}$ is equivalent to taking $\CT_{s'_1\cdots s'_N=1}$, the left-hand side is simply $q^{k} \cdot \Ihalf^{SU(N)_{-2N-1}}(q^{k/N}x;q) $. For the right-hand side, we use symmetry of $s_i$ which implies
		\begin{align*}
			\CT_{s_1\cdots s_N=1} s_1^{r} \Delta_{N+1}(\bs, x;q)\Delta_{N}(\bs^{-1};q) = \frac{1}{N} \CT_{s_1\cdots s_N=1} p_r(\bs) \Delta_{N+1}(\bs, x;q)\Delta_{N}(\bs^{-1};q).
		\end{align*}
		The right-hand side of \eqref{eq:change-variable-product} then becomes 
		$$ \frac{(-1)^k}{N} q^{-\frac{(2N-1)k^2-k}{2}} x^{-k} \cW_{2N+1, (2N+1)k}(x;q) .$$ 
		Equating these two expressions gives following relation:
		\begin{equation}
			\cW_{2N+1, (2N+1)k}(x;q) = N(-1)^k q^{\frac{(2N-1)k^2+k}{2}} x^k \cdot \Ihalf^{SU(N)_{-2N-1}}(q^{k/N}x;q) .
		\end{equation}
		Combining formula \eqref{eq:flavor-index-2N-1} for flavored $SU(N)_{-2N-1}$ half-index gives \eqref{eq:single-2N+1-div}.
	\end{proof}
	
	\ \\
	\noindent {\bf AI Declaration:}
	The authors used ChatGPT during preparation of this work, including for assisting of calculations, background and reference search, and readability improvement. The idea of using fermionic Fock space was conceived by the authors. All suggestions from ChatGPT were reviewed by the authors and changes were made by themselves. The authors take full responsibility for the accuracy and integrity of the final manuscript.
	\ \\

\end{document}